\documentclass[runningheads]{llncs}
\usepackage[T1]{fontenc}
\usepackage{graphicx}

\usepackage{listings}
\newcommand{\listingsttfamily}{\ttfamily}
\usepackage[dvipsnames]{xcolor}

\definecolor{dkorange}{rgb}{0.8,0.4,0}
\definecolor{dkgreen}{rgb}{0,0.6,0}
\definecolor{ltblue}{rgb}{0,0.4,0.4}
\definecolor{dkviolet}{rgb}{0.3,0,0.5}
\definecolor{dkblue}{rgb}{0.0,0.1,0.6}
\lstdefinelanguage{Coq}{
	mathescape=true,
	texcl=false,
	morekeywords=[1]{Section, Module, End, Require, Import, Export,
		Variable, Variables, Parameter, Parameters, Axiom, Hypothesis,
		Hypotheses, Notation, Local, Tactic, Reserved, Scope, Open, Close,
		Bind, Delimit, Definition, Let, Ltac, Fixpoint, CoFixpoint, Add,
		Morphism, Relation, Implicit, Arguments, Unset, Contextual,
		Strict, Prenex, Implicits, Inductive, CoInductive, Record,
		Structure, Canonical, Coercion, Context, Class, Global, Instance,
		Program, Infix, Theorem, Lemma, Corollary, Proposition, Fact,
		Remark, Example, Proof, Goal, Save, Qed, Defined, Hint, Resolve,
		Rewrite, View, Search, Show, Print, Printing, All, Eval, Check,
		Projections, inside, outside, Def},
	morekeywords=[2]{forall, exists, exists2, fun, fix, cofix, struct,
		match, with, end, as, in, return, let, if, is, then, else, for, of,
		nosimpl, when},
	morekeywords=[3]{Type, Prop, Set, true, false, option, Z, list, nat},
	morekeywords=[4]{pose, set, move, case, elim, apply, clear, hnf,
		intro, intros, generalize, rename, pattern, after, destruct,
		induction, using, refine, inversion, injection, rewrite, congr,
		unlock, compute, ring, field, fourier, replace, fold, unfold,
		change, cutrewrite, simpl, have, suff, wlog, suffices, without,
		loss, nat_norm, assert, cut, trivial, revert, bool_congr, nat_congr,
		symmetry, transitivity, auto, split, left, right, autorewrite, reflexivity},
	morekeywords=[5]{by, done, exact, tauto, romega, omega,
		assumption, solve, contradiction, discriminate},
	morekeywords=[6]{do, last, first, try, idtac, repeat},
	morekeywords=[7]{push, pop},
	morecomment=[s]{(*}{*)},
	showstringspaces=false,
	morestring=[b]",
	morestring=[d]’,
	tabsize=3,
	extendedchars=false,
	sensitive=true,
	breaklines=false,
	basicstyle=\footnotesize\listingsttfamily,
	captionpos=b,
	columns=[l]flexible,
	identifierstyle={\footnotesize\listingsttfamily\color{black}},
	keywordstyle=[1]{\bfseries\footnotesize\listingsttfamily\color{dkviolet}},
	keywordstyle=[2]{\bfseries\footnotesize\listingsttfamily\color{dkgreen}},
	keywordstyle=[3]{\bfseries\footnotesize\listingsttfamily\color{ltblue}},
	keywordstyle=[4]{\bfseries\footnotesize\listingsttfamily\color{blue}},
	keywordstyle=[5]{\footnotesize\listingsttfamily\color{red}},
	keywordstyle=[7]{\bfseries\footnotesize\listingsttfamily\color{BrickRed}},
	stringstyle=\footnotesize\listingsttfamily,
	commentstyle={\footnotesize\listingsttfamily\color{dkgreen}},
	literate=
	{\\forall}{{\color{dkgreen}{$\forall\;$}}}1
	{\\exists}{{$\exists\;$}}1
	{<-}{{$\leftarrow\;$}}1
	{=>}{{$\Rightarrow\;$}}1
	{==}{{\code{==}\;}}1
	{==>}{{\code{==>}\;}}1
	{->}{{$\rightarrow\;$}}1
	{<->}{{$\leftrightarrow\;$}}1
	{<==}{{$\leq\;$}}1
	{\#}{{$^\star$}}1
	{\\o}{{$\circ\;$}}1
	{\@}{{$\cdot$}}1
	{\/\\}{{$\wedge\;$}}1
	{\\\/}{{$\vee\;$}}1
	{++}{{\code{++}}}1
	{~}{{$\sim$}}1
	{\@\@}{{$@$}}1
	{\\mapsto}{{$\mapsto\;$}}1
	{\\hline}{{\rule{\linewidth}{0.5pt}}}1
    {\ }{{\ }}1
}[keywords,comments,strings]

\title{An Implicit Reversible Characterization \\ of Two-Way Bijections}
\author{Matteo Palazzo \and Luca Roversi}
\institute{Università degli Studi di Torino}

\definecolor{rust}{HTML}{B7410E}

\definecolor{revisiondarkgreen}{HTML}{006400}

\newcommand{\bijection}{{\normalfont\textsf{Bijection}}\xspace}

\newcommand{\scons}{\!::\!}
\newcommand{\spop}{\operatorname{pop}}
\newcommand{\spush}{\operatorname{push}}
\newcommand{\shead}{\operatorname{head}}

\newcommand{\stail}{\operatorname{tail}}
\newcommand{\sempty}{\operatorname{empty}}
\newcommand{\sreverse}{\operatorname{reverse}}

\newcommand{\twoway}{{\normalfont\textsf{Two-way}}\xspace}

\newcommand{\twowayb}{{\normalfont\textsf{Two-way bijection}}\xspace}
\newcommand{\twowaybs}{{\normalfont\textsf{Two-way bijections}}\xspace}

\newcommand{\onewayf}{{\normalfont\textsf{One-way bijection}}\xspace}
\newcommand{\onewayfs}{{\normalfont\textsf{One-way bijections}}\xspace}

\newcommand{\honest}{{\normalfont\textsf{Honest}}\xspace}

\newcommand{\ForNo}{{\normalfont\textsf{ForNo}}\xspace}

\newcommand{\ICC}{{\normalfont\textsf{ICC}}\xspace}

\newcommand{\RTM}{{\normalfont\textsf{RTM}}\xspace}

\newcommand{\RBS}{{\normalfont\textsf{RBS}}\xspace}

\newcommand{\ForNoS}{{\normalfont\textsf{ForNo}}\xspace}

\newcommand{\FP}{{\normalfont\textsf{FP}}\xspace}

\newcommand{\NPTIME}{{\normalfont\textsf{NP}}\xspace}

\newcommand{\PTIME}{{\normalfont\textsf{P}}\xspace}

\newcommand{\PT}{{\normalfont\textsf{P}}\xspace}

\newcommand{\TM}{{\normalfont\textsf{TM}}\xspace}

\newcommand{\TMs}{{\normalfont\textsf{TM}s}\xspace}

\newcommand{\blank}{{\normalfont \frak{b}}}
\newcommand{\zero}{{\normalfont \frak{0}}}
\newcommand{\one}{{\normalfont \frak{1}}}

\newcommand{\llangle}{\langle\!\langle}
\newcommand{\rrangle}{\rangle\!\rangle}

\newcommand{\ttt}[1]{{\normalfont\texttt{#1}}}

\usepackage{stmaryrd} 
\usepackage{xspace}
\usepackage{soul}
\usepackage{cancel}
\usepackage{hyperref}
\usepackage{textgreek}
\usepackage[switch]{lineno}

\usepackage{multirow}
\usepackage{bussproofs}
\usepackage{amssymb}
\usepackage{amsmath}

\usepackage{circledsteps}

\usepackage{tikz}
\usetikzlibrary{shapes}
\usetikzlibrary{arrows}
\usetikzlibrary{arrows.meta}
\usetikzlibrary{positioning}
\usetikzlibrary{decorations.pathreplacing}
\usetikzlibrary{matrix}
\usetikzlibrary{decorations.pathreplacing,calligraphy}
\usetikzlibrary{fit, positioning}

\usepackage{subcaption}
\usepackage{graphicx}

\usepackage{framed}
\usepackage{wrapfig}

\usepackage[misc,geometry]{ifsym}

\usepackage{stmaryrd}
\usepackage{xspace}
\usepackage{soul}
\usepackage{cancel}
\usepackage{textgreek} 
\usepackage[switch]{lineno}

\usepackage{multirow}
\usepackage{bussproofs}
\usepackage{amssymb}
\usepackage{amsmath}

\usepackage{circledsteps}

\usepackage{tikz}
\usetikzlibrary{shapes}
\usetikzlibrary{arrows.meta}
\usetikzlibrary{positioning}
\usetikzlibrary{decorations.pathreplacing}
\usetikzlibrary{matrix}
\usetikzlibrary{decorations.pathreplacing,calligraphy}
\usetikzlibrary{calc}

\usepackage{subcaption}
\usepackage{graphicx}

\usepackage{framed}
\usepackage{wrapfig}

\usepackage{color}

\usepackage{listings}
\usepackage{placeins}

\begin{document}

\maketitle

\begin{abstract}
We introduce \ForNo, an imperative, stack-based reversible computational model that characterizes \twowaybs through syntactic control of computational complexity and zero-garbage computation.

\end{abstract}

\section{Introduction}
In worst-case computational complexity, the intuition about the class of \onewayfs is that they are the set of bijective functions $f$ s.t. $f$ is computable in polynomial-time, while its inverse $f^{-1}$ is not \cite{KKO:TCS1985}.
If the class of \onewayfs is not empty \cite{arora2009computational,robshaw2011oneway}, each of its members is computable in polynomial time, but no polynomial-time algorithm recovers its input correctly from every possible output.
In fact, showing the existence of \onewayfs would imply \PTIME $\neq$ \NPTIME. 
\par
On the other hand, we recall that \twowaybs establish a domain where feasible invertibility holds, representing the set of bijective functions $f$ s.t. both $f$ and its inverse $f^{-1}$ are computable in polynomial-time.
Consequently, any characterization of \twowaybs can help to delineate the space where \onewayfs \emph{should fail} to exist because a bijective function efficiently computable in both directions is not a \onewayf.

Reversible computational models are a class of computational models in which, at each state of the computation, both the previous state and the next state are uniquely determined, meaning that computation can be ``reversed''. For this reason, they can be used to study both \onewayfs and \twowaybs from a different (non-classical) perspective.
Jacopini et al. \cite{DBLP:journals/siamdm/JacopiniMS90} first described the classes of \onewayfs and \twowaybs in terms of \emph{reversible Turing machines} (RTMs). Precisely, they showed that:
\begin{enumerate}
    \item a bijection $f$ belongs to the class of \twowaybs if and only if it is computable in polynomial-time by a reversible Turing machine without \emph{superfluous information}, where a reversible computation is without superfluous information if whenever the machine stops, its tape only contains the output and nothing else. Therefore, the input can be reconstructed backward starting from the output with no need of any further information.
    \item a bijection $f$ belongs to the class of \onewayfs if and only if it is computable in polynomial-time by a classical (non-reversible) Turing machine, but cannot be computed in polynomial-time by a reversible Turing machine without superfluous information.
\end{enumerate}

\paragraph{Motivations.}
The above observations justify the search of (relatively) simple-to-program formalisms equivalent to polynomial-time \RTM, adapting principles and techniques from \emph{Implicit Computational Complexity} (\ICC).

We recall that \ICC theory aims at defining complexity classes without setting resource limits external to the computational model itself, such as a clock.
\ICC uses tools from logic, formal languages, and algebra, among others, to control resource use through restrictions on how programs can be composed.
The result is that if $P$ is a program written in a computational model based on \ICC principles, then $P$ computes a function with a known asymptotic computational complexity.
Characterizing \twowaybs through an \ICC computational model could reveal structural properties of such bijections that extend beyond their mere definition. This perspective may help refine the class of functions in which \onewayfs \emph{could} potentially emerge.

\paragraph{Contributions.}
We introduce \ForNo, an imperative, stack-based, and reversible programming language that we prove to characterize \twowaybs both implicitly and with zero-garbage, that is, without superfluous information.

By ``\emph{stack-based}'' we mean that \ForNo assigns a stack (of natural numbers) to each of its variables.

By ``\emph{reversible}'' we mean that \ForNo is defined so that if any program $P$ produces a final state $\sigma'$, from an initial one $\sigma$, then the \emph{inverse program} $-P$ of $P$ belongs to \ForNo as well and generates $\sigma$ from $\sigma'$. Moreover, $-P$ is obtained from $P$ by a syntax-directed map.

By ``\emph{characterizes \twowaybs implicitly and with zero-garbage}'' we mean that \ForNo enjoys the following properties.
We prove that \ForNo is \FP-sound and \FP-complete. \FP-soundness guarantees that if a function is computable in \ForNo, then it is in \FP. \FP-completeness ensures that every \FP function can be computed in \ForNo.
We remark that \ForNo is \emph{implicitly} \FP-sound because it adheres to \ICC principles \cite{DalLago_2022}. That is, the programs in \ForNo adhere to syntactic constraints that inherently restrict computation length, eliminating reliance on ``external clocks'', unlike polynomial-time Turing Machines.
As a corollary, \ForNo characterizes \twowaybs with zero-garbage for the following two reasons:
\begin{enumerate}
\item
\FP-soundness and reversibility guarantee that if a \ForNo program $P$ computes a bijection $f$ with zero-garbage, then both $f$ and $f^{-1}$ are in \FP, which means that $f$ is a \twowayb;
\item
\FP-completeness guarantees that if $f$ is a \twoway \ \bijection, which implies that $f$ and $f^{-1}$ are in \FP, then two programs $P_f$ and $P_{f^{-1}}$ in \ForNo exist that compute them, respectively.
Applying reversible programming techniques, such as the
``Bennett trick,'' to both $P_f$ and $P_{f^{-1}}$ allows us
to build a program in \ForNo that computes $f$ with
zero-garbage.
\end{enumerate}

\paragraph{Related work.}
This work extends our previous preliminary work \cite{10.1007/978-3-031-97063-4_10}.
The zero-garbage characterization itself already appears as Theorem~4 of the preliminary paper. This version makes the Turing-machine and complexity conventions explicit and expands the compiler argument with a revised configuration encoding and detailed transition and iteration lemmas. In particular, the encoding stores the scanned symbol separately and removes the preliminary compiler's final \texttt{REMOVE-BLANKS} phase. This version also formally defines the control dependencies used in the soundness argument, gives a fuller account of the copy and Bennett-style constructions, and includes the Rocq proof of the primitive inverse laws in an appendix.

Moreover, to the best of our knowledge, Kristiansen's reversible computational model \RBS in \cite{DBLP:journals/scp/Kristiansen22} is the first study linking \ICC with reversible computational models. However, \RBS characterizes \PT \emph{decision problems}, rather than \FP \emph{functions}.
As a consequence, it \emph{reproduces part of the input as output}, meaning that, in general, \RBS programs leave \emph{spurious information} after their execution.

\paragraph{``Index''.}
Section~\ref{section:preliminaries} introduces preliminary notions such as Turing machines and computational complexity.
Section~\ref{section:forno} introduces \ForNo, its big-step operational semantics, and explains why \ForNo is reversible.
Sections~\ref{section:soundness} and~\ref{section:completeness} prove the \FP-soundness and \FP-completeness of \ForNo, respectively.
Section~\ref{section:twowaybijections} proves that \ForNo characterizes \twowaybs.
Section~\ref{section:conclusion} presents the conclusions and future works.

\section{Preliminaries}\label{section:preliminaries}
We recall the Turing machine (\TM) formalism from \cite{Axelsen2011WhatDR} we use in this paper. Without loss of generality, we fix the tape alphabet to the three-symbol set $\{\blank,\zero,\one\}$, where `$\blank$' is the \emph{blank symbol}. We consider deterministic \TM equipped with \emph{one} read/write tape extended indefinitely from left to right with blank symbols.

\begin{definition}[Turing machine] Let $\Sigma = \{\blank,\zero,\one\}$. A \TM $T$ is a tuple 
$$(Q,q_s,q_f,\Delta)$$ 
where, for any $n \geq 2$, $Q \subseteq \{1,\ldots,n\}$ is a finite set of \emph{local states},  
\[
\Delta \subseteq (Q\times[(\Sigma\times\Sigma)\cup\{\leftarrow,\downarrow,\rightarrow\}]\times Q) 
\]
is a partial relation defining the \emph{transition relation}, $q_s\in Q$ is the \emph{starting local state}, and $q_f\in Q$ is the \emph{final local state}. There must be no transition  $\delta\in\Delta$ leading out of $q_f$ nor into $q_s$. 
To ensure \emph{forward determinism}, $\Delta$ satisfies the following condition: for any two distinct transition triples $(q_1,t_1,q_1')$ and $(q_2,t_2,q_2')$ in $\Delta$, if $q_1=q_2$, then $t_1=(s_1,s_1')$ and $t_2=(s_2,s_2')$, where $s_1,s_1',s_2,s_2'\in\Sigma$ and $s_1\neq s_2$.
\end{definition}

\noindent Transition rules are either \emph{symbol rules} of the form $(q,(s,s'),q')$ or \emph{shift rules} of the form $(q,d,q')$ where $q,q'\in Q$, $s,s'\in\{\blank,\zero,\one\}$ and $d\in\{\leftarrow,\downarrow,\rightarrow\}$. A symbol rule says that if in the local state $q$ the tape head reads the symbol $s$, then it writes $s'$ and changes the local state to $q'$. A shift rule says that in the local state $q$ the tape head is moved in direction $d$ and the local state is set to $q'$.

\begin{definition}[Configuration]
A \emph{configuration} of a \TM $T$ is a tuple $(q,(l,s,r))$, where $q\in Q$ is the current local state; $l,r\in\{\blank,\zero,\one\}^*$ respectively represent the tape content to the left and right of the tape head; and $s \in \{\blank, \zero,\one\}$ is the symbol being scanned by the tape head.
In order to be unambiguous, we require $l$ to be a string that does not start with a blank symbol, and $r$ to be a string that does not end with a blank symbol. This way, only the significant characters of the tape are represented, that is, the infinite sequences of blank symbols that surround the tape to the left and right are omitted. 
We say that a configuration is \emph{final} if $q = q_f$, where $q_f$ is final local state of $T$.
\end{definition}

\begin{definition}[Computation step]
\label{definition:Computation step}
Let $C$ and $C'$ be two configurations of a \TM, and let $\delta$ be a transition rule. The relation
$C \rightsquigarrow^\delta C'$, read as ``$\delta$ can be \emph{applied} to $C$, \emph{yielding} $C'$'', is defined in Fig.~\ref{fig:deltaAppliableTo}. If there is no configuration $C'$ such that $C \rightsquigarrow^\delta C'$, we write $C \not\rightsquigarrow^\delta$, read as $\delta$ cannot be applied to $C$.''

Let $T$ be a \TM. We say that $C$ \emph{leads to} $C'$, written
$T \vdash C \rightsquigarrow C'$, if there exists a transition rule
$\delta \in \Delta$ such that $C \rightsquigarrow^\delta C'$.
We write $T \vdash C \not\rightsquigarrow$ if there is no transition rule of $T$ that can be applied to $C$.

Moreover, for every $n\in\mathbb{N}$, we define the $n$-step relation recursively by
\begin{align*}
T\vdash C\rightsquigarrow^0 C'
    &\quad\text{if and only if}
    && C=C',
\\
T\vdash C\rightsquigarrow^{n+1} C'
    &\quad\text{if and only if}&&
    \text{there exists a configuration $D$ such that}
\\ &&&
    T\vdash C\rightsquigarrow D
    \text{ and }
    T\vdash D\rightsquigarrow^n C'.
\end{align*}
We write $T\vdash C\rightsquigarrow^* C'$ if
$T\vdash C\rightsquigarrow^n C'$ for some $n\in\mathbb{N}$.
Thus, $\rightsquigarrow^*$ denotes the reflexive transitive closure
of $\rightsquigarrow$.
\end{definition}

\begin{figure}[t]
    \centering
    \begin{framed}
    \begin{tabular}{l l l l l}
    $(q,(l,s,r))$ &$\rightsquigarrow^{(q,(s,s'),q')}$ & $(q',(l,s',r))$ & & 
    \\[6pt]
    $(q,(l,s,r))$ &$\rightsquigarrow^{(q,\downarrow,q')}$ & $(q',(l,s,r))$ & &
    \\[6pt]
    $(q,(\epsilon,\blank,\epsilon))$ &$\rightsquigarrow^{(q,\leftarrow,q')}$ & $(q',(\epsilon,\blank,\epsilon))$ & & \qquad\quad(1) \\
    $(q,(\epsilon,s,\epsilon))$ &$\rightsquigarrow^{(q,\leftarrow,q')}$ & $(q',(\epsilon,\blank,s))$ &\text{with $s \neq \blank$} & \qquad\quad(2) \\ 
    $(q,(\epsilon,s,r))$ &$\rightsquigarrow^{(q,\leftarrow,q')}$ & $(q',(\epsilon,\blank,s \cdot r))$ &\text{with $r \neq \epsilon$} & \qquad\quad(3) \\
    $(q,(l\cdot a,\blank,\epsilon))$ &$\rightsquigarrow^{(q,\leftarrow,q')}$ & $(q',(l,a,\epsilon))$ & & \qquad\quad(4) \\
    $(q,(l\cdot a,s,\epsilon))$ &$\rightsquigarrow^{(q,\leftarrow,q')}$ & $(q',(l,a,s))$ &\text{with $s \neq \blank$} & \qquad\quad(5)\\
    $(q,(l\cdot a,s,r))$ &$\rightsquigarrow^{(q,\leftarrow,q')}$ & $(q',(l,a,s \cdot r))$ &\text{with $r \neq \epsilon$} & \qquad\quad(6)
    \\[6pt]
    $(q,(\epsilon,\blank,\epsilon))$ &$\rightsquigarrow^{(q,\rightarrow,q')}$ & $(q',(\epsilon,\blank,\epsilon))$ & & \qquad\quad(7)\\
    $(q,(\epsilon,s,\epsilon))$ &$\rightsquigarrow^{(q,\rightarrow,q')}$ & $(q',(s,\blank,\epsilon))$ &\text{with $s \neq \blank$} & \qquad\quad(8)\\ 
    $(q,(l,s,\epsilon))$ &$\rightsquigarrow^{(q,\rightarrow,q')}$ & $(q',(l \cdot s,\blank,\epsilon))$ &\text{with $l \neq \epsilon$} & \qquad\quad(9)\\
    $(q,(\epsilon,\blank,a\cdot r))$ &$\rightsquigarrow^{(q,\rightarrow,q')}$ &$(q',(\epsilon,a,r))$ & & \qquad\quad(10)\\
    $(q,(\epsilon,s,a\cdot r))$ &$\rightsquigarrow^{(q,\rightarrow,q')}$ & $(q',(s,a,r))$ &\text{with $s \neq \blank$} & \qquad\quad(11)\\
    $(q,(l,s,a \cdot r))$ &$\rightsquigarrow^{(q,\rightarrow,q')}$ & $(q',(l\cdot s,a,r))$ &\text{with $l \neq \epsilon$} & \qquad\quad(12)
    \end{tabular}
    \caption{Computation step $C \rightsquigarrow^\delta C'$}
    \label{fig:deltaAppliableTo}
    \end{framed}
\end{figure}

\subsection{Computability and Complexity}
We recall from \cite{JONES1999151} some computability and complexity notions and define the class \FP. 

\begin{definition}[\TM computations]
Let $T$ be a \TM. The \emph{computing function} $\llbracket T \rrbracket: \{\zero,\one\}^* \to \{\zero,\one\}^*$ is defined as:
\[
\llbracket T \rrbracket(x) = \begin{cases}
    $y$ &\text{if $T \vdash (q_s,(\epsilon,\blank,x)) \rightsquigarrow^* (q_f,(\epsilon,\blank,y))$} \\
    \bot &\text{otherwise}
\end{cases}
\]

Let $f  \in \{\zero,\one\}^* \to \{\zero,\one\}^*$. $T$ computes $f$ if and only if $\llbracket T \rrbracket$ is extensionally equivalent to $f$.
\end{definition}

\noindent 
Intuitively, let $T$ be in a starting configuration in which the tape contains only the input $x$, and the first blank character to the left of $x$ is being scanned.
Then $\llbracket T \rrbracket(x) = y$, if the execution of $T$ from the starting configuration \emph{ends} in a configuration in which the tape only contains $y$ and the first blank character to the left of $y$ is scanned. If the execution does not terminate, then $\llbracket T \rrbracket(x) = \bot$.

\begin{definition}[Length of a string]
Let $x \in \{\blank,\zero,\one\}^*$. We inductively define the \emph{length} $|x|$ of $x$ as:
\[
|\epsilon| = 0, \qquad\quad |a\cdot xs | = 1 + |xs| \enspace ,
\]
where $\epsilon$ is the empty string, $a \in \{\blank,\zero,\one\}$, $xs \in \{\blank,\zero,\one\}^*$, and for any pair of strings $w$ and $s$, $w\cdot s$ denotes the concatenation of $w$ and $s$.
\end{definition}

\begin{definition}[Time function]
Let $T \in \TM$ and $x \in \{\zero,\one\}^*$. 
We define $\operatorname{time}[T](x)$ as:
\[
\operatorname{time}[T](x) = \begin{cases}
t & \begin{array}{l}
\text{if $t$ is the least $t\in\mathbb{N}$ s.t. $T \vdash (q_s,(\epsilon,\blank,x))  \rightsquigarrow^t C_f$,}
\\ \text{for some final configuration $C_f$}
\end{array} \\ 
\bot &\text{otherwise}
\end{cases}
\enspace .
\]
\end{definition}

\begin{definition}[Time-bounded \TM]
Let $b:\mathbb{N} \to \mathbb{N}$. We define:
\[
\TM^{\operatorname{time}(b)} = \{T \in \TM \mid \forall x \in \{\zero,\one\}^*, \operatorname{time}[T](x) \neq \bot \land \operatorname{time}[T](x) \leq b(|x|)\}
\]
Continuing, we define 
\[
{\normalfont \textsf{TIME}}(b) = \{f \in \{\zero,\one\}^* \to \{\zero,\one\}^* \mid \exists T \in \TM^{\operatorname{time}(b)}, \text{T computes $f$}  \}
\enspace .
\]
\end{definition}

\begin{definition}[\FP]
We let
\[
\TM^{\operatorname{ptime}} = \underset{\text{$p$ polynomial}}{\bigcup}\TM^{\operatorname{time}(p)} \quad \text{and} \quad \FP = \underset{\text{$p$ polynomial}}{\bigcup}{\normalfont \textsf{TIME}}(p) \enspace.
\]
Let $T \in \TM^{\operatorname{ptime}}$. We say that $T$ is a \emph{polynomial-time \TM}. Let $f \in \FP$. We say that $f$ is \emph{computable in polynomial-time}.
\end{definition}

\begin{figure}[t]
    \centering
    \begin{framed}
    \begin{subfigure}{\textwidth}
        \centering
        \begin{lstlisting}
normal x {for x {push[1] y}};
normal y {for y {push[1] x}};
\end{lstlisting}
        \caption{A \ForNo program.}
    \label{fig:fornoProgram}
    \end{subfigure}

    \begin{subfigure}{\textwidth}
        \centering
    \begin{lstlisting}
normal x,y,z {
  push[1] x;
  for z {
    for x {push[1] y};
    for y {push[1] x}
  }
}
\end{lstlisting}
    \caption{A program \emph{not} in \ForNo.}
    \label{fig:fornoNOTProgram}
    \end{subfigure}

    \caption{\ForNo programs, example and counterexample.}
    \label{fig:comparison}
    \end{framed}
\end{figure}

\section{\ForNo, an implicit reversible characterization of \FP}\label{section:forno}

\noindent We introduce the syntax and semantics of \ForNo. 

\begin{definition}[Syntax of \ForNo]
\label{definition:Syntax of ForNo}
Let $\operatorname{Vars} = \{\normalfont{\ttt{x}, \ttt{y},\ttt{z},\ldots}\}$ be a countable set of variable names we range over by the meta-variable names $x, y, z, \ldots$. We define a grammar $\mathcal{T}$ of \emph{raw terms} as:
{\normalfont\small
\begin{align*}
	T & ::= A \mid
                T  \ttt{; } T \mid
                \ttt{if top($x$) = $n$ \{$T$\}} \mid
                \ttt{normal $N$ \{$S$\}}
\\
    N & ::= x \mid x \ttt{,} N
    \\
	A & ::=  \ttt{skip} \mid
	\ttt{push[$n$] $x$}
	\mid \ttt{pop[$n$] $x$}
    \\
    S & ::=  A
        \mid \texttt{$S$; $S$}
	\mid \ttt{if top($x$) = $n$ \{$S$\}}
	\mid \ttt{for $x$ $C$}
	\mid \ttt{rof $x$ $C$}
\\
    C & ::= \texttt{\{$S$\}} \mid \texttt{\{$S$\} $C$} \enspace ,
\end{align*}
}
where $n \in \mathbb{N}$ and $T$ is the start symbol of \emph{top-level programs}:
\begin{itemize}
    \item
    the \emph{atomic terms} $A$, among which we highlight ``\ttt{push[$n$] $x$}'' and ``\ttt{pop[$n$] $x$}'', which respectively push $n$ onto the stack in $x$ and attempt to remove $n$ from that stack, subject to conditions detailed out later;

    \item
    the \emph{sequential composition} ``$T\ttt{; }T$'' of two top-level programs;
    \item
    the \emph{selection} ``\ttt{if top($x$) = $n$ \{$T$\}}'' that executes a top-level program $T$, depending on the match between the top element $\ttt{top}\ x$ of a stack-variable $x$ and a given value $n$;

    \item
    the \emph{normal block}
``$\ttt{normal $N$ \{$S$\}}$'', where $N$ is a `\ttt{,}'-separated list of variables which we say are ``\emph{normal w.r.t. a safe term $S$}''.
\end{itemize}
\noindent
The start symbol of \emph{safe terms} is $S$, and among them there are:
\begin{itemize}
    \item
    the \emph{forward (finite) iteration} \ttt{for $x$ $C$};
    \item
    the \emph{backward (finite) iteration} \ttt{rof $x$ $C$},
\end{itemize}
\noindent
As a terminology, let us say that:
\begin{itemize}
    \item
``$x$ \emph{leads} \ttt{if}/\ttt{for}/\ttt{rof}'';
    \item
``\,$T$ and $S$ are a body'' in selections, normal blocks, forward/backward iterations.
\end{itemize}
\noindent
\ForNo contains terms generated from $\mathcal{T}$ such that:
\begin{enumerate}
    \item
    if $x$ leads a selection or an iteration with bodies $S_1, \ldots, S_n$, then $x$ is \emph{read-only} in the bodies, i.e. no atomic term in $S_1, \ldots, S_n$ can write $x$;
    \item
    variables that are normal w.r.t. a body $S$ are read-only in $S$ and are the only ones that can lead iterations in $S$.
\end{enumerate}
\end{definition}

Fig.~\ref{fig:fornoProgram} contains a well-formed example program in \ForNo. Instead, Fig.~\ref{fig:fornoNOTProgram} shows a program that cannot be in \ForNo because the variables \ttt{x} and \ttt{y}, which are declared as \ttt{normal}, are not read-only.

\subsection{\ForNo operational semantics}
We formally introduce the data domain, the notions of stores and states, and the big-step operational semantics of \ForNo.

Stacks over natural numbers are the data domain of \ForNo.

\begin{definition}[Stacks]
\label{definition:Stacks}
The set $\mathbb{S}_{\mathbb{N}}$ of \emph{stacks over natural numbers} is the least one containing the \emph{empty} stack $[ \, ]$, and for every $t\in\mathbb{S}_\mathbb{N}$ and $n \in \mathbb{N}$ the stack $n :: t$.
\par
Let $s \in \mathbb{S}_\mathbb{N}$.
We inductively define the \emph{length} $|s|$ of $s$ as:
\[
| \, \left[ \, \right] \, | = 0\qquad\quad |n::t| = 1+ |t| \enspace .
\]
\par
We assume that functions $\shead, \stail, \sempty$, and $\sreverse$ are given functions to operate on stacks 
according to their names.
 \end{definition}

A \ForNo state is a pair consisting of a store and an error counter. A store maps the variables to values in $\mathbb{S}_{\mathbb{N}}$. The error counter is a natural number that keeps track of operations on states that, otherwise, would lead to irreversible computations.

\begin{definition}[Stores]
\label{definition:Stores}
Let $\Phi$ be the set of all stores which are functions $\phi: \operatorname{Vars} \to \mathbb{S}_{\mathbb{N}}$.
For any store $\phi$,
any $x \in \operatorname{Vars}$ and
any $s \in \mathbb{S}_{\mathbb{N}}$,
we write $\phi[x \to s]$ to denote a store such that
$\phi[x \to s](z) = s$ if $z = x$, and $\phi[x \to s](z) = \phi(z)$ otherwise.

By $\varnothing$ we denote the store such that $\forall x, \varnothing(x) = [\,]$.
\end{definition}

\noindent
For instance, $\varnothing[\texttt{x}\to 1::[\,]\,]$  maps $\texttt{x}$ to the stack ``$1::[\,]$'' and every other variable to $[\,]$.

\begin{definition}[States]
\label{definition:States}
Let $\Omega$ be the set of all states which are pairs $(\phi, c)$ s.t. $\phi \in \Phi$, and $c\in \mathbb{N}$, which we call ``error counter''.

We call a state $(\phi,0)\in \Omega$ \emph{sound}, and a state $(\phi,c)\in \Omega$ such that $c > 0$ we say it is \emph{unsound} or \emph{broken}.

For every $\sigma = (\phi, c) \in \Omega$, writing $\sigma(x)$ means $\phi(x)$.
\end{definition}

\begin{definition}[\ForNo big-step semantics]
The \emph{big-step semantics} of \ForNo is in Fig.~\ref{fig:semantic}, where, for every $n\in\mathbb{N}$, the functions $\operatorname{pop}_n$ and $\operatorname{push}_n$ are defined in Fig.~\ref{fig:pop_push}.

A judgment $\langle P, \sigma \rangle \Downarrow \sigma'$ says that the execution of the program $P$ from a state $\sigma$ yields $\sigma'$.

A judgment $\Lbag s, L;\sigma\Rbag\Downarrow\sigma'$, where $L$ is a list of raw terms, $s$ is a stack and $\sigma, \sigma'$ are states, formalizes how to evaluate an iteration.
\end{definition}

\begin{figure}[t]
	\centering
    \begin{framed}
    \resizebox{1\textwidth}{!}{
    \centering
	\begin{tabular}{c}
		\bottomAlignProof
		\AxiomC{}
		\RightLabel{\scriptsize \textsc{skip}}
		\UnaryInfC{$\langle \ttt{skip}, \sigma \rangle \Downarrow \sigma$}
		\DisplayProof
        \qquad
        \bottomAlignProof
		\AxiomC{$\langle P, \sigma \rangle \Downarrow \sigma'$}
        \AxiomC{$\langle Q, \sigma' \rangle \Downarrow \sigma''$}
		\RightLabel{\scriptsize \textsc{seq}}
		\BinaryInfC{$\langle P\ttt{;}Q, \sigma \rangle \Downarrow \sigma''$}
		\DisplayProof
		\\ \\
		\bottomAlignProof
		\AxiomC{$\spop_n(\phi(x), c) = (s, c')$}
		\RightLabel{\scriptsize \textsc{pop}}
		\UnaryInfC{$\langle \ttt{pop[}n\ttt{]} \ x, (\phi, c) \rangle \Downarrow (\phi[x\to s],c')$}
		\DisplayProof
		\quad
		\bottomAlignProof
		\AxiomC{$\spush_n(\phi(x), c) = (s, c')$}
		\RightLabel{\scriptsize \textsc{push}}
		\UnaryInfC{$\langle \ttt{push[}n\ttt{]}\ x, (\phi, c) \rangle \Downarrow (\phi[x\to s],c')$}
		\DisplayProof
		\\ \\
		\bottomAlignProof
		\AxiomC{$\shead(\sigma(x)) = n \!\!$}
		\AxiomC{$\!\! \langle P, \sigma \rangle \Downarrow \sigma'$}
		\RightLabel{\scriptsize \textsc{if-eq}}
		\BinaryInfC{$\langle \ttt{if top($x$)=$n$ \{$P$\}}, \sigma \rangle \Downarrow \sigma'$}
		\DisplayProof
		\qquad
		\bottomAlignProof
		\AxiomC{$\sempty(\sigma(x)) \lor \shead(\sigma(x)) \neq n$}
		\RightLabel{\scriptsize \textsc{if-neq}}
		\UnaryInfC{$\langle \ttt{if top($x$)=$n$ \{$P$\}}, \sigma \rangle \Downarrow \sigma$}
		\DisplayProof
		\\ \\
		\bottomAlignProof
		\AxiomC{$\Lbag\, \sigma(x), [P_0, \ldots, P_n], \sigma \,\Rbag\ \Downarrow \sigma'$}
		\RightLabel{\scriptsize \textsc{for}}
		\UnaryInfC{$\langle \ttt{for}\ x\ \{P_0\} \ldots \{P_n\}, \sigma \rangle \Downarrow \sigma'$}
		\DisplayProof
		\qquad
		\bottomAlignProof
		\AxiomC{$\Lbag \sreverse(\sigma(x)), [P_0, \ldots, P_n], \sigma \,\Rbag\ \Downarrow \sigma'$}
		\RightLabel{\scriptsize \textsc{rof}}
		\UnaryInfC{$\langle \ttt{rof}\ x\ \{P_0\} \ldots \{P_n\}, \sigma \rangle \Downarrow \sigma'$}
		\DisplayProof
        \\ \\
		\bottomAlignProof
		\AxiomC{$\langle T, \sigma \rangle \Downarrow \sigma'$}
		\RightLabel{\scriptsize \textsc{normal}}
		\UnaryInfC{$\langle \ttt{normal}\ N\ \{T\}, \sigma \rangle \Downarrow \sigma'$}
		\DisplayProof
		\qquad\qquad
        \bottomAlignProof
        \AxiomC{}
		\RightLabel{\scriptsize \textsc{base}}
		\UnaryInfC{$\Lbag\, [\,], [P_0,\ldots,P_n], \sigma \,\Rbag\ \Downarrow \sigma$}
		\DisplayProof
        \\ \\
        \bottomAlignProof
		\AxiomC{$\langle P_{\operatorname{min}(i,n)}, \sigma \rangle \Downarrow \sigma''$}
		\AxiomC{$\Lbag\, t, [P_0,\ldots,P_n], \sigma'' \,\Rbag\ \Downarrow \sigma'$}
		\RightLabel{\scriptsize \textsc{step}}
		\BinaryInfC{$\Lbag\, i \scons t, [P_0,\ldots,P_n], \sigma \,\Rbag\ \Downarrow \sigma'$}
		\DisplayProof
    \end{tabular}
    }
	\caption{Big-step semantics of \ForNoS.}
	\label{fig:semantic}
    \end{framed}
\end{figure}

\begin{figure}[t]
    \centering
\begin{framed}
\begin{subfigure}{0.9\textwidth}
\begin{align*}
\spop_n(s, 0) &= \begin{cases}
(s, 1) & \ \text{if $\sempty(s)$ or $\shead(s) \neq n$} \\
(\stail(s), 0) & \ \text{if $\shead(s) = n$}
\end{cases} \\
\spop_n(s, c + 1) &= \begin{cases}
(s, c + 2) & \ \text{if $\sempty(s)$ or $\shead(s) \neq n$} \\
(s, c + 1) & \ \text{if $\shead(s) = n$}
\end{cases}
\end{align*}
\caption{Inductive definition of $\operatorname{pop}_n$ for $n \in \mathbb{N}$}
    \label{fig:pop}
\end{subfigure}

\vspace{\baselineskip}

\begin{subfigure}{0.9\textwidth}
\begin{align*}
\spush_n(s, 0) &= (n \scons s, 0) \\
\spush_n(s, c + 1) &= \begin{cases}
(s, c) & \ \text{if $\sempty(s)$ or $\shead(s) \neq n$} \\
(s, c + 1) & \  \text{otherwise}
\end{cases}
\end{align*}
\caption{Inductive definition of $\operatorname{push}_n$ for $n \in \mathbb{N}$}
    \label{fig:push}
\end{subfigure}

\caption{Definition of $\operatorname{pop}_n$ and $\operatorname{push}_n$ for $n \in \mathbb{N}$}
    \label{fig:pop_push}
\end{framed}
\end{figure}
\noindent
We start by commenting on the most standard rules in Fig.~\ref{fig:semantic}.
\begin{itemize}
    \item
    A selection ``\ttt{if top($x$)=$n$ {$P$}}'' executes $P$ if the top element of the stack contained in $x$ is equal to $n$, and does nothing otherwise.

    \item
    A forward iteration ``\ttt{for $x$ \{$P_0$\} $\ldots$ \{$P_n$\}}'' performs one iteration for each element of the stack contained in $x$, scanning its elements from top to bottom, acting as follows:
    \begin{itemize}
        \item if $i$ is the currently scanned element and $i \leq n$, then $P_i$ is executed;
        \item if $i$ is the currently scanned element, but $i > n$, the body $P_n$ is executed, assuming the role of ``default case''.
    \end{itemize}
    Since the number of iterations equals the length of the stack contained in $x$,
    the iteration is ``\emph{on notation}'', by analogy to Recursion on Notation in \cite{DBLP:journals/cc/BellantoniC92}.

    \item
    The backward iteration is analogous to the forward iteration, except that it scans the elements of the stack contained in $x$ from bottom to top.
\end{itemize}

\paragraph{Interpreting ``\ttt{push[$n$] $x$}'' and  ``\ttt{pop[$n$] $x$}''.}
Intuitively, ``\ttt{push[$n$] $x$}'' can be thought of as a standard push of $n$ onto the stack contained in $x$. By contrast, ``\ttt{pop[$n$] $x$}'' is more restrictive than a standard ``pop'' to ensure that ``\ttt{pop[$n$] $x$}'' and ``\ttt{push[$n$] $x$}'' are effectively mutually inverse. This is why the rules \textsc{push} and \textsc{pop} in Fig.~\ref{fig:semantic} rely on the eponymous functions in Fig.~\ref{fig:pop_push} which concretely formalize how to manage a state and the error counter it contains.

\par
We start by detailing out the interpretation of ``\ttt{pop[$n$] $x$}''.
\begin{itemize}
\item Suppose we interpret ``\ttt{pop[$n$] $x$}'' in a \emph{sound} state, i.e. such that the error counter $c$ holds $0$.
If $n$ is at the top of the stack (contained in) $x$, it simply pops $n$.
Otherwise, it must be that $n$ is not the top of $x$ or $x$ is the empty stack $[\,]$.
Popping $n$ would lead to a non-reversible state because we would destroy it.
In that case, $\operatorname{pop}_n$ leaves $x$ unchanged but increments the error counter.
This records that we have avoided to irreversibly act on a state.

\item
Suppose we interpret ``\ttt{pop[$n$] $x$}'' in an \emph{unsound} state, i.e. such that the error counter $c$ holds a value strictly greater than $0$.
Popping is forbidden, but two cases must be distinguished.
If $n$ is the top of $x$, then ``\ttt{pop[$n$] $x$}'' is equivalent to \ttt{skip}.
Otherwise, if $n$ is not the top of $x$, or $x$ is the empty stack $[\,]$, then the error counter is incremented by one.
\end{itemize}

The behavior of ``\ttt{push[$n$] $x$}'' is simpler.
\begin{itemize}
    \item
    Let us assume to interpret ``\ttt{pop[$n$] $x$}'' in a \emph{sound} state with $c = 0$.
    It is safe to push $n$ onto $x$ because the operation is trivially reversible.
    \item
    Let us assume to interpret ``\ttt{pop[$n$] $x$}'' in an \emph{unsound} state with $c > 0$.

    The function $\operatorname{push}_n$ is designed as the reverse of $\operatorname{pop}_n$ just
    decreasing the error counter according to the stack $x$ and its top element, if any.
\end{itemize}

\begin{example}
Let $\phi$  be any store.
\begin{itemize}
\item Interpreting ``$\ttt{pop[0] x}$'' in state ``$(\phi[\ttt{x} \to 0 :: 1 :: [\,]\,],0)$'' allows us to write
\begin{align}
\label{align:pop on two elements}
\langle\ttt{pop[0] x},(\phi[\ttt{x} \to 0 :: 1 :: [\,]\,],0)\rangle &\Downarrow (\phi[\ttt{x} \to 1 :: [\,]\,],0)
\enspace ,
\end{align}
in which $\spop_{0}$ pops $0$ from \ttt{x}.

\item
Interpreting ``$\ttt{pop[0] x}$'' in state ``$(\phi[\ttt{x} \to 1 :: [\,]\,],0)$'' allows us to write
\begin{align}
\label{align:pop on one element}
\langle\ttt{pop[0] x},(\phi[\ttt{x} \to 1 :: [\,]\,],0)\rangle &\Downarrow (\phi[\ttt{x} \to 1 :: [\,] \,],1)
\enspace ,
\end{align}
in which $\spop_{0}$ cannot pop $0$ from \ttt{x} because its top is not $0$. However, it increments the error counter.
\end{itemize}
\noindent
Without the counter, both
\eqref{align:pop on two elements} and~\eqref{align:pop on one element} would generate an identical final store, starting from two different stores, breaking reversibility.
So, the error counter allows to separate two states containing the same store.
\end{example}

\subsection{Reversibility}
For any \ForNo program $P$ we can syntactically obtain the inverse program $-(P)$.

\begin{definition}[Syntactic Inversion] The map $-(\cdot): \mathcal{T} \to \mathcal{T}$ is
\begin{align*}
-(\ttt{skip}) & = \ttt{skip}
\\
-(\ttt{$P$; $Q$}) & = \ttt{$-(Q)$; $-(P)$}
\\
-(\ttt{if top($x$)=$n$ \{$P$\}}) &= \ttt{if top($x$)=$n$ \{$-(P)$\}}
\\
-(\ttt{for $x$ \{$P_0$\} $\ldots$ \{$P_n$\}}) &= \ttt{rof $x$ \{$-(P_0)$\} $\ldots$ \{$-(P_n)$\}}
\\
-(\ttt{rof $x$ \{$P_0$\} $\ldots$ \{$P_n$\}}) &= \ttt{for $x$ \{$-(P_0)$\} $\ldots$ \{$-(P_n)$\}}
\\
-(\ttt{normal $V$ \{$Q$\}}) &= \ttt{normal $V$ \{$-(Q)$\}}
\\
-(\ttt{push[$n$] x}) & = \ttt{pop[$n$] x}
\\
-(\ttt{pop[$n$] x}) & = \ttt{push[$n$] x}
\end{align*}
\noindent
For brevity, we will sometimes omit the parentheses, writing $-P$ instead of $-(P)$.
\end{definition}

The composition $P\ttt{; }-P$ behaves like the identity, for every $P$.

\begin{lemma}[$\operatorname{pop}_n$ and $\operatorname{push}_n$ are inverses of each other]
\label{lemma:pop_push_inverses}
For every $n \in \mathbb{N}$, for every $s \in \mathbb{S}_\mathbb{N}$ and $c \in \mathbb{N}$, \[\spop_n(\spush_n(s,c)) = (s,c) = \spush_n(\spop_n(s,c)) \enspace .\]
\end{lemma}

\begin{proof}
By cases. A full proof by means of the proof assistant \textsf{Rocq/Coq} which we recall for ease of reference in Appendix \ref{section:coq}\footnote{
The \textsf{Rocq} code is available at {\begingroup
\hypersetup{urlcolor=black}
\href{https://github.com/MatteoPalazzo/FORNO}{\ttt{https://github.com/MatteoPalazzo/FORNO}}
\endgroup}}
is originally presented in~\cite{EPTCS441.13}.
\qed
\end{proof}

\begin{theorem}[\ForNo is reversible]
\label{theorem:ForNo is reversible}
Let $P\in\ForNo$. Then for every $\sigma \in \Omega$,
\[\langle P\ttt{;} -P, \sigma \rangle \Downarrow \sigma \enspace .\]
\end{theorem}
\begin{proof}
By structural induction on $P$.
\begin{enumerate}
    \item
    If $P$ is either \ttt{push[$n$] $x$} or \ttt{pop[$n$] $x$} for some $n\in\mathbb{N}$ and $x\in\operatorname{Vars}$, the statement holds by Lemma~\ref{lemma:pop_push_inverses}.
    \item
    If $P$ is \ttt{for $x$ \{$P_0$\} $\ldots$ \{$P_n$\}} for some $x\in\operatorname{Vars}$ and $P_0,\ldots,P_n\in\mathcal{T}$ the interesting case is with a $\sigma \in \Omega$ such that
    \[\sigma(x) = x_0 :: \ldots :: x_m :: [\,] \enspace , \]
    for some $x_0,\ldots,x_m \in \mathbb{N}$.
    At each iteration, every element of $\sigma(x)$ determines which among \ttt{\{$P_0$\} $\ldots$ \{$P_n$\}} is executed. Therefore, interpreting \ttt{$P$; $-P$} from $\sigma$ amounts to interpreting:
    \begin{align}
\label{align:ForNo reversible FOR ROF}
\ttt{$P_{\operatorname{min}(x_0,n)}$; $\ldots$; $P_{\operatorname{min}(x_m,n)}$; skip; $-P_{\operatorname{min}(x_m,n)}$; $\ldots$; $-P_{\operatorname{min}(x_0,n)}$}
\enspace .
\end{align}
\noindent
from $\sigma$. By (structural) induction, for every $i$
\[
\langle P_{\operatorname{min}(x_i,n)}
\ttt{; skip; }
-P_{\operatorname{min}(x_i,n)}, \sigma\rangle\Downarrow\sigma
\enspace ,\]
so we can substitute $P_{\operatorname{min}(x_i,n)}
\ttt{; skip; }
-P_{\operatorname{min}(x_i,n)}$ with $\ttt{skip}$.
This equivalence applies stepwise to the whole~\eqref{align:ForNo reversible FOR ROF}, and we are done.

    \item If $P$ is \ttt{rof $x$ \{$P_0$\} $\ldots$ \{$P_n$\}} for some $x\in\operatorname{Vars}$ and $P_0,\ldots,P_n\in\mathcal{T}$, then the proof is analogous to the previous case.

    \item The remaining cases are obvious or available in the literature.
\end{enumerate} \qed
\end{proof}

\subsection{Computing functions in \ForNo}
We conclude this section by introducing the notion of function computed by a \ForNo program, as we did for Turing machines.

\begin{definition}[Encoding strings as stacks]
\label{definition:Encoding strings as stacks}
Let $\llangle \cdot \rrangle: \{\blank,\zero,\one\} \to \mathbb{N}$ be defined as:
$\llangle \blank \rrangle = 0$, $\llangle \zero \rrangle = 1$, and $\llangle \one \rrangle = 2$.

We overload the notation by saying that an encoding $\llangle x \rrangle$ of a string $x \in \{\blank,\zero,\one\}^*$ is a stack inductively defined as:
\[ \llangle \epsilon \rrangle = [\,] \qquad\quad \llangle a \cdot xs \rrangle = \llangle a \rrangle \scons \llangle xs \rrangle \enspace ,\]
where $a\in\{\blank,\zero,\one\}$ and $xs \in\{\blank,\zero,\one\}^*$.
\end{definition}

\begin{definition}[Computing functions in {\ForNo}]\label{definition:computingFunctionsInForno}
Let $f : \{\zero,\one\}^* \to \{\zero,\one\}^*$ and let $P \in \ForNo$.
\begin{enumerate}
\item
$P$ \emph{computes} $f$ if and only if there exist variables $in,out$ in $P$, not necessarily distinct, such that for every $x\in\{\zero,\one\}^*$ 
\[
\langle P,(\varnothing[in \to \llangle x \rrangle],0)\rangle \Downarrow \tau
\]
for some state $\tau$ such that $\tau(out) = \llangle f(x) \rrangle$.

\item $P$ \emph{computes} $f$ \emph{soundly} if and only if there
exist variables $in,out$ in $P$, not necessarily distinct,
such that for every $x\in\{\zero,\one\}^*$
\[
\langle P,(\varnothing[in\to\llangle x\rrangle],0)\rangle
\Downarrow\tau_x
\]
for some \emph{sound} state $\tau$ such that $\tau(out) = \llangle f(x) \rrangle$.

\item $P$ \emph{computes} $f$ \emph{cleanly} if and only if there
exist variables $in,out$ in $P$, not necessarily distinct,
such that for every $x\in\{\zero,\one\}^*$,
\[
\langle P,(\varnothing[in\to\llangle x\rrangle],0)\rangle \Downarrow (\varnothing[out\to\llangle f(x)\rrangle],0)
\]
\end{enumerate}
\end{definition}
\noindent
Depending on the choice of the input and output variables, the same \ForNo program may compute different functions.

\begin{theorem}[Inverse programs compute inverse functions]\label{theorem:inverseProgramInverseFunctions}
Let $f: \{\zero,\one\}^* \to \{\zero,\one\}^*$ be a bijective function. Let $P_f$ be a \ForNo program.
Then $P_f$ cleanly computes $f$ if and only if $-P_f$ cleanly computes $f^{-1}$.
\end{theorem}

\section{\ForNo is sound w.r.t. \FP}\label{section:soundness}
We show that \ForNo is sound w.r.t. \FP, meaning that it can compute \emph{only} functions in \FP.
To do so, we build on notions and terminologies from Kristiansen and Niggl's \cite{Kristiansen2004OnTC}, and Kasai and Adachi's \cite{DBLP:journals/jcss/KasaiA80}.
Specifically, \cite{Kristiansen2004OnTC} introduces the notion of \emph{stack programs}, a class of programs that manipulate stacks using push and pop operations, with iterative constructs performing one iteration for each element of the stack being iterated over. 
To study the complexity of such programs, they introduce the notion of \emph{variable control dependency}.
By their very nature, programs in \ForNo can be seamlessly translated into stack programs. Consequently, the notions and results of~\cite{Kristiansen2004OnTC} can be carried over to the setting of \ForNo.

\begin{definition}[Variable control dependency]
Let $P\in\ForNo$. Let $x,y$ be two variables in $P$. 
Then $x \prec_P y$ if within $P$ there is a $\ttt{push}$ or a $\ttt{pop}$ on $y$ occurring inside an iteration led by $x$. The relation $\to_P$ is the transitive closure of $\prec_P$. If $x \to_P y$, then we say that $x$ \emph{controls} $y$.
\end{definition}
\noindent
For instance, if $P$ is ``\ttt{for $x$ \{ push[$n$] $y$\} }'', then $x \prec_P y$.

Simple programs are free of \emph{cyclic variable control dependencies} inside loops.
\begin{definition}[Simple programs]
Let $P\in\ForNo$. Then $P$ is \emph{simple} if there is no iteration in $P$ with body $Q$ containing a variable $x$ s.t. $x \to_{Q} x$.
\end{definition}
\noindent
For instance, let $E$ be the term in Fig.~\ref{fig:fornoNOTProgram} and $E_b$ be the body of its outermost \ttt{for}. Notice that $E$ is not a valid \ForNo program. Violating the syntactic constraints of \ForNo allows to obtain the cyclic control dependency $\ttt{x} \to_{E_b} \ttt{x}$. Therefore, $E$ contains a loop inside which there is a cyclic control dependency and is thus not simple.

The terminology ``simple programs'' is taken from \cite{DBLP:journals/jcss/KasaiA80}, which contains preliminary results that are further developed and extended in \cite{Kristiansen2004OnTC}.
In particular, \cite[Section 6]{Kristiansen2004OnTC} shows that simple stack programs\footnote{\cite{Kristiansen2004OnTC} does not use the terminology ``simple programs''.} compute only functions in \FP. Closely following the proof in \cite{Kristiansen2004OnTC}, it is possible to prove that simple \ForNo programs can only compute functions in \FP.

\begin{theorem}[Simple \ForNo programs \FP-soundness]
Let $P\in\ForNo$. If $P$ is simple, then every function computed by $P$ is in $\FP$.
\end{theorem}

\noindent The intuition is that if $x \to_Q x$,
then $x$ controls the growth of its own length.
Nesting the self-control of the growth of $x$ inside an iteration led by another variable $z$ allows an exponential blow-up of the length of $x$: at each iteration the length of $x$ grows, which causes the length of $x$ to grow even more at the next iteration. 
Eventually, this require an exponential time just to write the stack.
Simple programs, by excluding such cyclic dependencies, avoid this exponential behavior, guaranteeing polynomial-time soundness.

To effectively show that $\ForNo$ is sound w.r.t. \FP it is enough to show that every \ForNo program is simple.

\begin{lemma}[Inversion preserves simplicity]
Let $P\in\ForNo$. Then $P$ is simple if and only if $-P$ is simple.
\end{lemma} 

\begin{theorem}[\ForNo programs are simple]
Every $P\in\ForNo$ is simple.
\end{theorem}

\begin{proof}
By definition, every iteration in $P$ occurs only inside some instance of ``$\ttt{normal}\ V\ \{Q\}$''. Moreover, we recall that such normal blocks cannot themselves be nested inside other normal blocks or iterations.
For a contradiction, let us assume that ``$x \to_Q x$'' in $Q$ of ``$\ttt{normal}\ V\ \{Q\}$''.
Then 
(i) $x \in V$, since $x$ leads an iteration in $Q$, and 
(ii) $x$ is written by a \ttt{push} or \ttt{pop} operation.
The syntactic constraints in Def.~\ref{definition:Syntax of ForNo} would therefore rule out ``$\ttt{normal}\ V\ \{Q\}$'' from \ForNo.
\qed
\end{proof}

\begin{theorem}[\ForNo is sound w.r.t. \FP]\label{theorem:FPTIME-soundness}
Let $P\in\ForNo$. Then every function computed by $P$ is in $\FP$.
\end{theorem}

To conclude, we remark that the original notion of ``variable control dependency'' in \cite{Kristiansen2004OnTC} ignores \ttt{pop} operations because they do not increase stack size, and hence cannot lead to exponential growth: a pop is harmless in a non-reversible computational model. 
However, in reversible contexts it can be harmful to have a negated \ttt{pop} becoming a \ttt{push}.
This is why variables declared as \ttt{normal} in \ForNo cannot be written by either \ttt{pop} or \ttt{push}.

\section{\ForNo is complete w.r.t. \FP}\label{section:completeness}
We show that \ForNo is complete w.r.t. \FP, meaning that it can compute \emph{all} the functions in \FP.
To do so, we define a \emph{compiler function} $\llbracket \cdot \rrbracket$ that maps every polynomial-time \TM $T$ into a \ForNo program $\llbracket T \rrbracket$ that simulates $T$. The definition of $\llbracket \cdot \rrbracket$ is inspired by \cite{Kristiansen2004OnTC}, with some adjustments due to the reversibility and syntactic constraints of \ForNo.

\paragraph{Encoding a \TM configuration.} We start by defining how a \TM configuration is encoded by $\llbracket T \rrbracket$.
\begin{definition}[Encoding configurations]
\label{definition:Encoding configurations}
A \ForNo state $\sigma$ \emph{encodes} a configuration $C = (q,(l,s,r))$, written $\sigma \simeq C$ if and only if:
\begin{enumerate}
    \item $\sigma$ is sound;
    \item $\sigma(\ttt{q}) = q :: g$, for some $g \in \mathbb{S}_{\mathbb{N}}$ (see Def.~\ref{definition:Stores});
    \item $\sigma(\ttt{lft}) = \llangle \operatorname{reverse}(l) \rrangle$ (see Defs.~\ref{definition:Stacks} and~\ref{definition:Encoding strings as stacks});
    \item $\sigma(\ttt{scan)} = \llangle s \rrangle :: g$, for some $g \in \mathbb{S}_{\mathbb{N}}$;
    \item $\sigma(\ttt{rgt}) = \llangle r \rrangle$.
\end{enumerate}
\end{definition}
Intuitively, a configuration $C = (q,(l,s,r))$ is encoded through the set of variables \ttt{q}, \ttt{lft}, \ttt{scan} and \ttt{rgt}, as follows.
The variable \ttt{q} is the stack holding the current local state $q$ of the \TM $T$ on its top.
The variable \ttt{lft} is the stack representing the sequence of symbols $l$ strictly to the left of $T$ head, the topmost element of \ttt{lft} representing the symbol immediately to the left of the head. 
The variable \ttt{scan} is the stack whose top is the character $s$ currently scanned by $T$.
The variable \ttt{rgt} is the stack representing the sequence of symbols $r$ strictly to the right of $T$ head, the topmost element of \ttt{rgt} representing the symbol immediately to the right of the head. 
\begin{remark}
\label{remark: top q and scan relelvant}
Only the top elements of \ttt{q} and \ttt{scan} are  relevant; the remaining ones are considered as garbage.
\end{remark}

\begin{example}
Let $C = (2,(\one\zero\zero,\zero,\blank\one\zero))$ be a \TM configuration. Let $\sigma$ be a sound \ForNo state s.t.:
\begin{itemize}
    \item $\sigma(\ttt{q}) = 2 :: 5 :: [ \, ]$;
    \item $\sigma(\ttt{lft})$ = $\llangle \zero \rrangle :: \llangle \zero \rrangle :: \llangle \one \rrangle :: [ \, ]$;
    \item $\sigma(\ttt{scan}) = \llangle \zero \rrangle :: [ \, ]$;
    \item $\sigma(\ttt{rgt})$ = $\llangle \blank \rrangle :: \llangle \one \rrangle :: \llangle \zero \rrangle :: [ \, ]$
    \enspace ,
\end{itemize}
\noindent
where the second element $5$ in \ttt{q} could be any other arbitrary value, because irrelevant.
Then $\sigma \simeq C$, i.e. $\sigma$ encodes $C$.
\end{example}

\begin{figure}[t!]
    \centering
    \begin{framed}
    \centering
    \begin{lstlisting}[basicstyle=\ttfamily, numbers=left, numbersep=5pt, numberstyle=\tiny, xleftmargin=5pt, stepnumber=1]
push[$q_s$] q; $\label{line:compile:initQ}$
push[$\llangle \blank \rrangle$] scan; $\label{line:compile:initScan}$
// Here $\llbracket T \rrbracket$ is in state $\sigma_s$
POLYNOMIAL$_p$; $\label{line:compile:polynomial}$
normal p {for p {SIMULATE}} $\label{line:compile:simulate}$
\end{lstlisting}
    \caption{The program $\llbracket T \rrbracket$, where 
    $p$ is the polynomial upper bound to the number of transition of a \TM $T$,
    $q_s$ is the initial state of $T$, and
    $\sigma_s$ is the state $ (\emptyset[\ttt{q} \rightarrow q_s :: [\,], \ \ttt{lft} = [\,], \ \ttt{scan} \rightarrow \llangle \blank \rrangle :: [\,], \ \ttt{rgt} \rightarrow \llangle x \rrangle], \ 0)$
    .}
    \label{fig:compile}
    \end{framed}
\end{figure}

\paragraph{The program $\llbracket T \rrbracket$, an overview.} Let $T = (Q,q_s,q_f,\Delta)$ be a polynomial-time \TM computing a function $f: \{\zero,\one\}^* \to \{\zero,\one\}^*$, where $Q = \{1,\ldots,n\}$ and $\Delta = \{\delta_1,\ldots,\delta_k\}$, for some $n,k\in\mathbb{N}$.
Let $p$ be the polynomial upper bound of $T$, s.t. $T$ halts after at most $p(|x|)$ transitions, for every input $x$. Without lack of generality we can assume that $p$ is defined as $p(z) = az^b+c$ for some $a,b,c\in\mathbb{N}$ s.t. $b\geq 1$.
We use this polynomial $p$ as the bound of the program $\llbracket T \rrbracket$ in Fig.~\ref{fig:compile}.
We remark that the variable \ttt{rgt} is not explicitly mentioned by $\llbracket T \rrbracket$, but we assume it exists because we use it as the input/output variable since it represents the sequence of symbols strictly to the right of $T$ head. Finally, let $x$ be the input string of $T$.
Since $\llbracket T \rrbracket$ expects $\llangle x \rrangle$ as its input, the input state of $\llbracket T \rrbracket$ is $\sigma_{in} = (\emptyset[\ttt{rgt} \rightarrow \llangle x \rrangle],0)$.
Lines \ref{line:compile:initQ} and \ref{line:compile:initScan} in Fig.~\ref{fig:compile} initialize the variables \ttt{q} and \ttt{scan}, after which $\llbracket T \rrbracket$ enters a state $\sigma_s$ which encodes the initial configuration $C_s= (q_s,(\epsilon,\blank,x))$ of $T$, i.e.
\[
\sigma_s = (\emptyset[\ttt{q} \rightarrow q_s :: [\,], \ \ttt{lft} = [\,], \ \ttt{scan} \rightarrow \llangle \blank \rrangle :: [\,], \ \ttt{rgt} \rightarrow \llangle x \rrangle], \ 0) \enspace .
\]
\noindent
At line \ref{line:compile:polynomial} in Fig.~\ref{fig:compile}, \ttt{POLYNOMIAL}$_p$  computes the polynomial upper bound to the number of transition that $\llbracket T \rrbracket$ must simulate, pushing $p(|x|)$ elements onto \ttt{p}, according to Fig.~\ref{fig:polynomial}.

Finally, line~\ref{line:compile:simulate}
iterates the simulation of one transition as many times as the length of \ttt{p}, simulating all the transitions of $T$ from $C_s$.
Therefore, $\llbracket T \rrbracket$ reaches a sound state $\sigma_f$ s.t.:
\[
\sigma_f(\ttt{q}) = q_f:: g_1 , \quad \sigma_f(\ttt{lft}) = [\,], \quad \sigma_f(\ttt{scan}) = \llangle \blank \rrangle :: g_2, \quad \sigma_f(\ttt{rgt}) = \llangle f(x) \rrangle
\]
for some garbage values $g_1,g_2$,
which encodes the final configuration $C_f = (q_f,\epsilon,\blank,f(x))$ of $T$.
We can conclude that  $\llbracket T \rrbracket$ simulates $T$, therefore computing $f$.

\begin{figure}[t!]
    \centering
    \begin{framed}
        \begin{align*}
&\begin{array}{l}
       \\
       \\
       \\
    \end{array}
\overbrace{\texttt{push[0] p;}
\ldots 
\texttt{push[0] p;}}^{\text{$c$ times}} \\[-0.4cm]
& \phantom{\{} \ttt{normal rgt \{} \\
    &\quad \underbrace{
\begin{array}{l}
\texttt{for rgt \{for rgt \{$\ldots$ for rgt \{push[0] p\}\}\};} \\
\ldots \\
\texttt{for rgt \{for rgt \{$\ldots$ for rgt \{push[0] p\}\}\} \}}
\end{array}}_{\text{$b$ times}}
    \!\!\left. \begin{array}{l}
       \\
       \\
       \\
    \end{array}\right\}
\text{$a$ times}
\end{align*}
    \caption{\ttt{POLYNOMIAL$_p$}, where $p$ is the polynomial upper bound of $T$.}
    \label{fig:polynomial}
    \end{framed}
\end{figure}

\paragraph{Computing the polynomial-time upper bound.}
For any $a, c \in \mathbb{N}$ and $b \in \mathbb{N}$, with $b \geq 1$, the following lemma says that \ttt{POLYNOMIAL}$_p$ in Fig.~\ref{fig:polynomial} computes the value of any polynomial $p(x) = ax^b + c$,
and that $p(|x|)$ becomes the length of the variable \ttt{p}, leading the simulation of a given polynomial-time \TM $T$.

\begin{lemma}[Correctness of \ttt{POLYNOMIAL$_p$}]
\label{lemma:Correctness of POLYNOMIAL}
Let $p(z)=az^b+c$ for some $a,b,c\in\mathbb{N}$ with $b\geq 1$.
Let $x\in\{\zero,\one\}^*$, and let $\sigma$ be a sound state
such that $\sigma(\ttt{rgt})=\llangle x\rrangle$ and
$\sigma(\ttt{p})=[\,]$. Then
$\langle\ttt{POLYNOMIAL}_p,\sigma\rangle\Downarrow\tau$
for some sound state $\tau$ such that
\[
|\tau(\ttt{p})|=p(|x|)
\quad\text{and}\quad
\tau(v)=\sigma(v)\ \text{for every variable }v\neq\ttt{p}.
\]
In particular, if $\sigma\simeq C$ for a Turing-machine
configuration $C$, then $\tau\simeq C$.
\end{lemma}
The intuitive reason why Lemma~\ref{lemma:Correctness of POLYNOMIAL}  holds is that every loop in \ForNo performs as many iterations as the length of its leading variable. Moreover, Fig.~\ref{fig:polynomial} writes only to \ttt{p}
(through \ttt{push[0] p}) and reads \ttt{rgt} only as an
iteration leader, so every other variable and the zero error
counter remain unchanged.

\begin{figure}[t]
    \centering
    \begin{framed}
    \centering
    \begin{lstlisting}[basicstyle=\ttfamily, numbers=left, numbersep=5pt, numberstyle=\tiny, xleftmargin=5pt, stepnumber=1]
$\textcolor{gray}{\ttt{// copy the top of q on top of q\_curr}}$
if top(q) = 0 {push[0] q_curr}; $\label{line:simulateGetQ}$
$\ldots$; 
if top(q) = $n$ {push[$n$] q_curr};
$\textcolor{gray}{\ttt{// copy the top of scan on top of scan\_curr}}$
if top(scan) = $\llangle \blank \rrangle$ {push[$\llangle \blank \rrangle$] scan_curr}; 
if top(scan) = $\llangle \zero \rrangle$ {push[$\llangle \zero \rrangle$] scan_curr}; 
if top(scan) = $\llangle \one \rrangle$ {push[$\llangle \one \rrangle$] scan_curr};$\label{line:simulateGetScan}$
TRANSITION$_1$; $\ldots$; TRANSITION$_k$ $\label{line:simulate:transitions}$
\end{lstlisting}
    \caption{The structure of \ttt{SIMULATE}, where $n$ and $k$ are the number of states and transition rules of $T$, respectively.}
    \label{fig:simulate}
    \end{framed}
\end{figure}
\begin{figure}[t]
    \centering
    \begin{framed}
    \begin{subfigure}{\textwidth}
        \centering
        \begin{lstlisting}
if top(q_curr) = $q$ {
  push[$q'$] q;
  MOVE$_d$; }
\end{lstlisting}
        \caption{Simulation of a shift rule $\delta_i = (q,d,q')$ with $d\in\{\leftarrow,\downarrow,\rightarrow\}$.}
    \label{fig:simulateShiftRule}
    \end{subfigure}
    
    \begin{subfigure}{\textwidth}
        \centering
    \begin{lstlisting}
if top(q_curr) = $q$  {
  if top(scan_curr) = $\llangle s \rrangle$ {
    push[$q'$] q;
    push[$\llangle s' \rrangle$] scan; }}
\end{lstlisting}
    \caption{Simulation of a write rule $\delta_i = (q,(s,s'),q')$.}
    \label{fig:simulateWriteRule}
    \end{subfigure}

    \caption{\ttt{TRANSITION}$_i$ simulating a transition $\delta_i$.}
    \label{fig:transition}
    \end{framed}
\end{figure}

\paragraph{Simulating a transition.}
Fig.~\ref{fig:simulate} illustrates the structure of \ttt{SIMULATE}, the core of $\llbracket T \rrbracket$. At every iteration at Line~\ref{line:compile:simulate} in Fig.~\ref{fig:compile},
\ttt{SIMULATE} starts by identifying the current state and scanned character, storing them in \ttt{q\_curr} and \ttt{scan\_curr}, respectively (Lines~\ref{line:simulateGetQ} through~\ref{line:simulateGetScan} in Fig.~\ref{fig:simulate}).
Then, at Line~\ref{line:simulate:transitions} of Fig.~\ref{fig:simulate},
\[
\ttt{TRANSITION$_1$; \ldots; TRANSITION$_k$}
\]
is defined to simulate \emph{exactly} one transition among
 $\Delta = \{ \delta_1, \ldots, \delta_k \}$. This is possible because $T$ is forward deterministic, choosing a shift rule or a symbol rule depending either on the current state only, or on the pair (current state, currently scanned character), respectively. This describes exactly the behavior of \ttt{TRANSITION}$_i$ in Fig.~\ref{fig:simulateShiftRule} and~\ref{fig:simulateWriteRule}, for every $i\in\{1,\ldots, k\}$. Clearly, if \ttt{q\_curr} encodes $q_f$, none of the transitions at Line~\ref{line:simulate:transitions} in Fig.~\ref{fig:simulate} is triggered.
 The following lemma states these observations formally.

\begin{lemma}[Correctness of \ttt{SIMULATE}]
\label{lemma:Correctness of SIMULATE}
Let $T$ be a polynomial-time $\TM$. For every state $\sigma$ and configuration $C$ s.t. $\sigma \simeq C$ (see Def.~\ref{definition:Encoding configurations}):
\begin{enumerate}
    \item
     \label{lemma:Correctness of SIMULATE 1}
    if $C$ is a final configuration, then $\langle \ttt{SIMULATE}, \sigma \rangle \Downarrow \tau$, for some $\tau \simeq C$\footnote{In general, even though $\sigma$ and $\tau$ encode the same configuration $C$, they can differ from each other.
    Indeed, \ttt{SIMULATE} can alter variables encoding the configuration $C$. However,
    the values of the key parts of \ttt{q}, \ttt{lft}, \ttt{scan} and \ttt{rgt} that drive the simulation are preserved.};
    \item
    \label{lemma:Correctness of SIMULATE 2}
    if $T \vdash C \rightsquigarrow C'$ (see Def.~\ref{definition:Computation step}), for some configuration $C'$, then $\langle \ttt{SIMULATE}, \sigma \rangle \Downarrow \tau$, for some $\tau \simeq C'$;

    \item
    \label{lemma:Correctness of SIMULATE 3}
    if $T\vdash C\rightsquigarrow^n C'$ for some
    $n\in\mathbb{N}$ and configuration $C'$, then
    \[
      \Lbag b,[\ttt{SIMULATE}],\sigma\Rbag\Downarrow\tau
    \]
    for every $b\in\mathbb{S}_{\mathbb{N}}$ s.t. $|b|=n$, and some $\tau\simeq C'$;

    \item
    \label{lemma:Correctness of SIMULATE 4}
    if $T\vdash C\rightsquigarrow^n C_f$ for some
    $n\in\mathbb{N}$ and final configuration $C_f$, then
    \[
      \Lbag b,[\ttt{SIMULATE}],\sigma\Rbag\Downarrow\tau
    \]
    for every $b\in\mathbb{S}_{\mathbb{N}}$ s.t. $|b|\geq n$, and  some $\tau\simeq C_f$.
\end{enumerate}
\end{lemma}
\noindent
Item~\ref{lemma:Correctness of SIMULATE 3} of Lemma~\ref{lemma:Correctness of SIMULATE} holds because
it follows by induction on $n$ from item~\ref{lemma:Correctness of SIMULATE 2} and the
\textsc{base} and \textsc{step} rules in Fig.~\ref{fig:semantic}.
For $n=0$, the control stack is empty, $C'=C$, and the state is
unchanged. For $n+1$, the first call to \ttt{SIMULATE} yields a state
encoding the immediate successor configuration; the induction
hypothesis applies to the remaining $n$ elements of the control stack.
For item~\ref{lemma:Correctness of SIMULATE 4} of Lemma~\ref{lemma:Correctness of SIMULATE}, item~\ref{lemma:Correctness of SIMULATE 3} reaches a state encoding $C_f$ after the first
$n$ iterations. Each remaining iteration preserves that encoding
by item~\ref{lemma:Correctness of SIMULATE 1}.

\paragraph{Simulating the transitions of a \TM.}
This means simulating every possible move of the head on the \TM tape.
From Def.~\ref{definition:Encoding configurations}, we recall that the simulation relies on the invariant:
``\emph{every} configuration can \emph{always} be reconstructed as a quadruple (\ttt{top(q)},\ttt{lft}, \ttt{top(scan)}, \ttt{rgt})''. We keep stressing (see Remark~\ref{remark: top q and scan relelvant}) that no other value than the top of \ttt{q} and of \ttt{scan} is relevant.

We are going to discuss on how to simulate the rules (1) -- (6) in Fig.~\ref{fig:deltaAppliableTo} by incrementally defining \ttt{MOVE}$_\leftarrow$.

\begin{figure}[b!]
\centering
    \begin{framed}
        \centering
        \begin{lstlisting}[basicstyle=\ttfamily, numbers=left, numberstyle=\tiny, xleftmargin=10pt, stepnumber=1]
$\textcolor{gray}{\ttt{// the top of rgt becomes the currently scanned symbol}}$
if top(scan) = $\llangle \blank \rrangle$ { push[$\llangle\blank\rrangle$] rgt }; $\label{line:copyScanRgt1}$ 
if top(scan) = $\llangle \zero \rrangle$ { push[$\llangle \zero \rrangle$] rgt }; $\label{line:copyScanRgt5 simple}$
if top(scan) = $\llangle \one \rrangle$ { push[$\llangle \one \rrangle$] rgt }; $\label{line:copyScanRgt6 simple}$
$\textcolor{gray}{\ttt{// the currently scanned symbol becomes the top of lft}}$
if top(lft) = $\llangle \blank \rrangle$ { push[$\llangle \blank \rrangle$] scan }; $\label{line:copylftScan3 simple}$ 
if top(lft) = $\llangle \zero \rrangle$ { push[$\llangle \zero \rrangle$] scan }; $\label{line:copylftScan4 simple}$
if top(lft) = $\llangle \one \rrangle$ { push[$\llangle \one \rrangle$] scan }; $\label{line:copylftScan5 simple}$
\end{lstlisting}
        \caption{Basic, \emph{not yet complete}, definition of \ttt{MOVE}$_\leftarrow$ that can simulate a head move when the tape to both sides of the head \emph{is not infinitely $\blank$-filled}. }
    \label{fig:implement move left simple}
    \end{framed}
\end{figure}

\begin{figure}[t!]
    \centering
\begin{framed}
\centering
    \begin{subfigure}{0.9\textwidth}
\centering
 \begin{tikzpicture}
        \node (A) at (0,0) {$(\zero\textcolor{dkgreen}{\zero},\textcolor{violet}{\one},\blank\one\zero)$};
        \node (B) at (6,0) {$(\zero,\textcolor{dkgreen}{\zero},\textcolor{violet}{\one}\blank\one\zero)$};
   
        \draw[->] (A) -- node[below] {move to the left} (B);
    \end{tikzpicture}
    \caption{A tape configuration before and after the head moves to the left.}
    \label{fig:TM move left example simple}
    \end{subfigure}

    \vspace{\baselineskip}
    \begin{subfigure}{0.9\textwidth}

\centering
 \begin{tikzpicture}
        
        \node (lft) at (-2,-4) {
        $\begin{array}{c}
             \textcolor{dkgreen}{\llangle \zero \rrangle} \\
             \rotatebox{90}{::} \\
             \llangle \zero \rrangle \\
             \rotatebox{90}{::} \\
             \left[\,\right] \\
             \phantom{\llangle \one \rrangle} \\
             \phantom{\rotatebox{90}{::}} \\
             \phantom{\llangle \zero \rrangle} \\
             \phantom{\rotatebox{90}{::}} \\[6pt]
             \ttt{lft}
        \end{array}$
        };
        \node (scan) at (-1,-4) {
        $\begin{array}{c}
             \textcolor{violet}{\llangle \one \rrangle} \\
             \rotatebox{90}{::} \\
             \left[\,\right] \\
             \phantom{\llangle \zero \rrangle} \\
             \phantom{\rotatebox{90}{::}} \\
             \phantom{\llangle \zero \rrangle} \\
             \phantom{\rotatebox{90}{::}} \\
             \phantom{\llangle \zero \rrangle} \\
             \phantom{\rotatebox{90}{::};} \\[6pt]
             \ttt{scan}
        \end{array}$
        };
        \node (rgt) at (0,-4) {
        $\begin{array}{c}
             \llangle \blank \rrangle \\
             \rotatebox{90}{::} \\
             \llangle \one \rrangle \\
             \rotatebox{90}{::} \\
             \llangle \zero \rrangle \\
             \rotatebox{90}{::} \\
             \left[\,\right] \\
             \phantom{\rotatebox{90}{::}} \\
             \phantom{\llangle \zero \rrangle}  \\[6pt]
             \ttt{rgt}
        \end{array}$
        };

        \node (lft1) at (5,-4) {
        $\begin{array}{c}
             \llangle \zero \rrangle \\
             \rotatebox{90}{::} \\
             \left[\,\right] \\
             \phantom{\llangle \zero \rrangle} \\
             \phantom{\rotatebox{90}{::}} \\
             \phantom{\llangle \zero \rrangle} \\
             \phantom{\rotatebox{90}{::}} \\
             \phantom{\llangle \zero \rrangle} \\
             \phantom{\rotatebox{90}{::}} \\[6pt]
             \ttt{lft}
        \end{array}$
        };
        \node (scan1) at (6,-4) {
        $\begin{array}{c}
             \textcolor{dkgreen}{\llangle \zero \rrangle} \\
             \rotatebox{90}{::} \\
             \textcolor{violet}{\llangle \one \rrangle} \\
             \rotatebox{90}{::} \\
             \left[\,\right] \\
             \phantom{\llangle \zero \rrangle} \\
             \phantom{\rotatebox{90}{::}} \\
             \phantom{\llangle \zero \rrangle} \\
             \phantom{\rotatebox{90}{::};} \\[6pt]
             \ttt{scan}
        \end{array}$
        };
        \node (rgt1) at (7,-4) {
        $\begin{array}{c}
            \textcolor{violet}{\llangle \one \rrangle} \\
             \rotatebox{90}{::} \\
             \llangle \blank \rrangle \\
             \rotatebox{90}{::} \\
             \llangle \one \rrangle \\
             \rotatebox{90}{::} \\
             \llangle \zero \rrangle \\
             \rotatebox{90}{::} \\
             \left[\,\right] \\[6pt]
             \ttt{rgt}
        \end{array}$
        };

        \draw[->] (lft.north) to[out = 22.5, in = 155.5] node[above] {secondly, pop} ([xshift=-0.15cm]scan1.north);
        \draw[->] ([xshift=0.15cm]scan.north) to[out = 50, in = 130] node[above] {firstly, copy} (rgt1.north);
        \draw[->] (rgt) -- node[above] {\ttt{MOVE}$_\leftarrow$} (lft1);
    \end{tikzpicture}

    \caption{\ForNo encoding of the tape configuration before and after a leftward move of the head.}
    \label{fig:FORNO move left example simple}
    \end{subfigure}
    
    \caption{Simulating a leftward tape head move, when the tape on both sides of the head \emph{is not} infinitely $\blank$-filled.}
    \label{fig:move left example simple}

    \end{framed}
\end{figure}

We start by defining \ttt{MOVE}$_\leftarrow$ as in Fig.~\ref{fig:implement move left simple} which is enough to simulate (5) and (6) in Fig.~\ref{fig:deltaAppliableTo}; Fig.~\ref{fig:TM move left example simple} gives an instance of (6).
This is the simplest case because \emph{none} of the tapes of the \TM on both sides of the head \emph{is} infinitely $\blank$-filled.
Fig.~\ref{fig:TM move left example simple} shows that \ttt{MOVE}$_\leftarrow$ pushes the top of \ttt{scan} on \ttt{rgt} and pops the top of \ttt{lft} to push it on top of \ttt{scan}\footnote{
\ttt{MOVE}$_\leftarrow$ behaves coherently with the above invariant. It does not pop the initial value on top of \ttt{scan} because it is enough to copy it on top of \ttt{rgt} before hiding it below the top of \ttt{lft}.
That way, the whole content of \ttt{lft}, \emph{only} the top element of \ttt{scan}, and the whole content of \ttt{rgt} represent the configuration $(\zero,\textcolor{dkgreen}{\zero},\textcolor{violet}{\one}\blank\one\zero)$ in Fig.~\ref{fig:TM move left example simple}.
}.

\begin{figure}[b!]
\centering
\begin{framed}
\centering
\begin{lstlisting}[basicstyle=\ttfamily, numbers=left, numberstyle=\tiny, xleftmargin=10pt, stepnumber=1]
$\textcolor{gray}{\ttt{// the top of rgt becomes the currently scanned symbol}}$
if top(scan) = $\llangle \blank \rrangle$ { push[$\llangle\blank\rrangle$] rgt }; $\label{line:copyScanRgt3}$ $\label{line:copyScanRgt4 12}$
if top(scan) = $\llangle \zero \rrangle$ { push[$\llangle \zero \rrangle$] rgt }; $\label{line:copyScanRgt5 12}$
if top(scan) = $\llangle \one \rrangle$ { push[$\llangle \one \rrangle$] rgt }; $\label{line:copyScanRgt6 12}$
$\textcolor{gray}{\ttt{// the currently scanned symbol becomes the top of lft}}$
EMPTY(lft, empty); $\label{line:copylftScan1 12}$
if top(empty) = 1 { push[$\llangle \blank \rrangle$] scan }; $\label{line:copylftScan2 12}$
if top(lft) = $\llangle \blank \rrangle$ { push[$\llangle \blank \rrangle$] scan }; $\label{line:copylftScan3 12}$ 
if top(lft) = $\llangle \zero \rrangle$ { push[$\llangle \zero \rrangle$] scan }; $\label{line:copylftScan4 12}$
if top(lft) = $\llangle \one \rrangle$ { push[$\llangle \one \rrangle$] scan }; $\label{line:copylftScan5 12}$
$\textcolor{gray}{\ttt{// pop the top symbol of lft, which is the new scanned symbol}}$
if top(empty) = 0 { $\label{line:popLft1 12}$
  if top(scan) = $\llangle \blank \rrangle$ { pop[$\llangle \blank \rrangle$] lft }; $\label{line:popLft2 12}$
  if top(scan) = $\llangle \zero \rrangle$ { pop[$\llangle \zero \rrangle$] lft }; $\label{line:popLft3 12}$
  if top(scan) = $\llangle \one \rrangle$ { pop[$\llangle \one \rrangle$] lft }} $\label{line:popLft4 12}$
\end{lstlisting}
 \caption{Improved \ttt{MOVE}$_\leftarrow$ implementation, not yet complete.}
 \label{fig:FORNO move left empty partial implementation}
 \end{framed}
\end{figure}

\begin{figure}[t!]
\centering
\begin{framed}
\centering 
\begin{lstlisting}
push[1] $e$;
if top($x$) = $\llangle \blank \rrangle$ {push[0] $e$};
if top($x$) = $\llangle \zero \rrangle$ {push[0] $e$};
if top($x$) = $\llangle \one \rrangle$ {push[0] $e$};
\end{lstlisting}
\caption{\ttt{EMPTY}$(x,e)$, where $x$ and $e$ are variable names s.t. $x\neq e$, sets the top of $e$ to $1$ if $x$ is empty, otherwise to $0$.}
\label{fig:FORNO EMPTY implementation}
\end{framed}
\end{figure}

\begin{figure}[t!]
\centering
\begin{framed}
  \centering
  \begin{subfigure}{0.9\textwidth}
    \centering
    \begin{tikzpicture}
        \node (A) at (0,0) {$(\textcolor{dkgreen}{\blank},\textcolor{red}{\zero},\one\zero)$};
        \node (B) at (6,0) {$(\textcolor{violet}{\blank},\textcolor{dkgreen}{\blank},\textcolor{red}{\zero}\one\zero)$};
   
        \draw[->] (A) -- node[below] {move to the left} (B);
    \end{tikzpicture}
    \caption{A tape configuration before and after the head moves to the left.}
    \label{fig:TM move left example empty left}
 \end{subfigure}
 
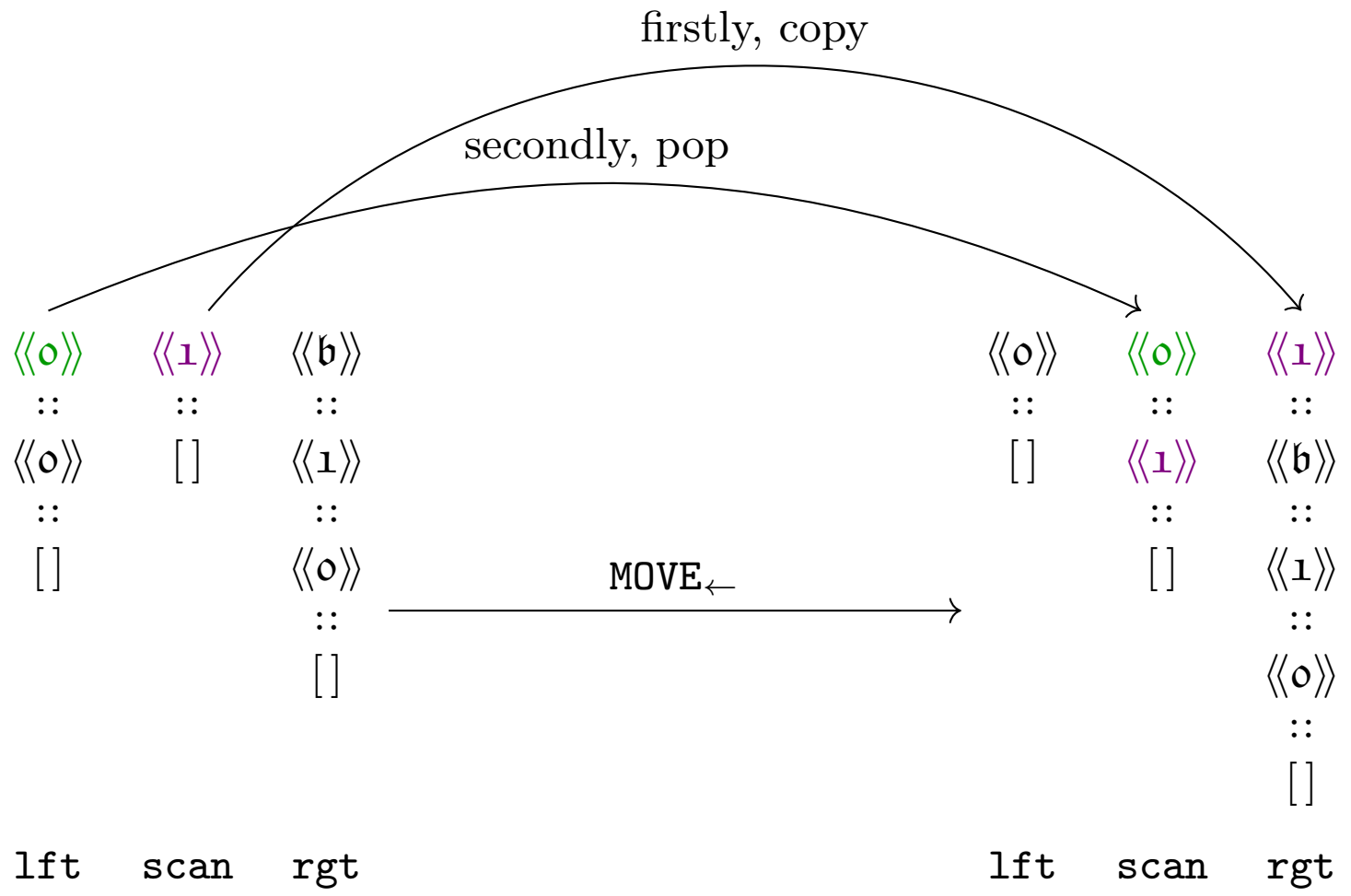
\vspace{\baselineskip}
 \begin{subfigure}{0.9\textwidth}
 \centering
 \begin{tikzpicture}
        \node (lft) at (-2,-4) {
        $\begin{array}{c}
             \left[\,\right] \\
             \phantom{\llangle \zero \rrangle} \\
             \phantom{\rotatebox{90}{::}} \\
             \phantom{\llangle \zero \rrangle} \\
             \phantom{\rotatebox{90}{::}} \\
             \phantom{\llangle \zero \rrangle} \\
             \phantom{\rotatebox{90}{::}} \\
             \phantom{\llangle \zero \rrangle} \\
             \phantom{\rotatebox{90}{::}} \\[6pt]
             \ttt{lft}
        \end{array}$
        };
        \node (scan) at (-1,-4) {
        $\begin{array}{c}
             \textcolor{red}{\llangle \zero \rrangle} \\
             \rotatebox{90}{::} \\
             \left[\,\right] \\
             \phantom{\llangle \zero \rrangle} \\
             \phantom{\rotatebox{90}{::}} \\
             \phantom{\llangle \zero \rrangle} \\
             \phantom{\rotatebox{90}{::}} \\
             \phantom{\llangle \zero \rrangle} \\
             \phantom{\rotatebox{90}{::};} \\[6pt]
             \ttt{scan}
        \end{array}$
        };
        \node (rgt) at (0,-4) {
        $\begin{array}{c}
             \llangle \one \rrangle \\
             \rotatebox{90}{::} \\
             \llangle \zero \rrangle \\
             \rotatebox{90}{::} \\
             \left[\,\right] \\
             \phantom{\rotatebox{90}{::}} \\
             \phantom{\llangle \zero \rrangle}  \\
             \phantom{\textcolor{red}{\llangle \blank \rrangle}} \\
             \phantom{\rotatebox{90}{::}} \\[6pt]
             \ttt{rgt}
        \end{array}$
        };

        \node (lft1) at (5,-4) {
        $\begin{array}{c}
             \left[\,\right] \\
             \phantom{\llangle \zero \rrangle} \\
             \phantom{\rotatebox{90}{::}} \\
             \phantom{\llangle \zero \rrangle} \\
             \phantom{\rotatebox{90}{::}} \\
             \phantom{\llangle \zero \rrangle} \\
             \phantom{\rotatebox{90}{::}} \\
             \phantom{\llangle \zero \rrangle} \\
             \phantom{\rotatebox{90}{::}} \\[6pt]
             \ttt{lft}
        \end{array}$
        };
        \node (scan1) at (6,-4) {
        $\begin{array}{c}
             \textcolor{dkgreen}{\llangle \blank \rrangle} \\
             \rotatebox{90}{::} \\
             \textcolor{red}{\llangle \zero \rrangle} \\
             \rotatebox{90}{::} \\
             \left[\,\right] \\
             \phantom{\llangle \zero \rrangle} \\
             \phantom{\rotatebox{90}{::}} \\
             \phantom{\llangle \zero \rrangle} \\
             \phantom{\rotatebox{90}{::};} \\[6pt]
             \ttt{scan}
        \end{array}$
        };
        \node (rgt1) at (7,-4) {
        $\begin{array}{c}
            \textcolor{red}{\llangle \zero \rrangle} \\
             \rotatebox{90}{::} \\
             \llangle \one \rrangle \\
             \rotatebox{90}{::} \\
             \llangle \zero \rrangle \\
             \rotatebox{90}{::} \\
             \left[\,\right] \\[6pt]
             \phantom{\rotatebox{90}{::}} \\
             \phantom{\llangle \blank \rrangle} \\
             \ttt{rgt}
        \end{array}$
        };
        
        \draw[->] (lft.north) to[out = 22.5, in = 155.5] node[above] {\qquad\qquad\quad secondly, push \emph{a new}  $\textcolor{dkgreen}{\llangle\blank \rrangle}$} ([xshift=-0.15cm]scan1.north);
        \draw[->] ([xshift=0.15cm]scan.north) to[out = 50, in = 130] node[above] {firstly, copy} (rgt1.north);
        \draw[->] (rgt) -- node[above] {\ttt{MOVE}$_\leftarrow$} (lft1);
    \end{tikzpicture}

   \caption{\ForNo encoding of the tape configuration before and after a leftward move of the head.}
   \label{fig:FORNO move left example empty left}
  \end{subfigure}
    
 \caption{Simulating a leftward tape head move when the tape to the left of the head \emph{is infinitely $\blank$-filled}, regardless of the situation of the rest of the tape.}
 \label{fig:move left empty left}
 \end{framed}
\end{figure}

We continue by extending the definition of \ttt{MOVE}$\leftarrow$ as in Fig.~\ref{fig:FORNO move left empty partial implementation}, to simulate also (2), and (3) in Fig.~\ref{fig:deltaAppliableTo}, handling the case in which \emph{the tape to the left of the head is infinitely $\blank$-filled}, independently of how the rest of the tape is set.

Fig.~\ref{fig:move left empty left} is an example to show how \ttt{MOVE}$\leftarrow$ in Fig.~\ref{fig:FORNO move left example empty left} simulates the instance of (3) in Fig.~\ref{fig:TM move left example empty left}.
The assumption ``the left side of the tape is infinitely $\blank$-filled'' is modeled by the occurrence of $\textcolor{dkgreen}{\blank}$ in the starting configuration of Fig.~\ref{fig:TM move left example empty left} which, according to Definition~\ref{definition:Encoding configurations}, we \emph{invariantly} model by an empty \ttt{lft} variable as in Fig.~\ref{fig:FORNO move left example empty left}.
Moving the head to the left shows a new $\textcolor{violet}{\blank}$ in Fig.~\ref{fig:TM move left example empty left} because, after the move, the tape to the left of the head remains infinitely $\blank$-filled and \texttt{lft} must remain empty, as illustrated in Fig.~\ref{fig:FORNO move left example empty left}.
This is obtained as follows from the version of \ttt{MOVE}$\leftarrow$ in Fig.~\ref{fig:FORNO move left empty partial implementation}:

\begin{enumerate}
    \item once the top of \ttt{scan} has been pushed on \ttt{rgt}, line~\ref{line:copylftScan1 12} checks if \ttt{lft} is empty by calling \ttt{EMPTY} which, in that case, leaves \ttt{{empty}} set to \ttt{1}, according to Fig.~\ref{fig:FORNO EMPTY implementation};
    \item with \ttt{{empty}} set to \ttt{1}, line~\ref{line:copylftScan2 12} generates $\llangle\blank\rrangle$ on top of \ttt{scan}, ideally ``taken'' from the left infinitely $\blank$-filled tape;
    \item
    otherwise, if \ttt{{empty}} is set to \ttt{0}:
    \begin{itemize}
        \item
        \ttt{scan} is modified by one of the lines~\ref{line:copylftScan3 12}--\ref{line:copylftScan5 12},  but not by line~\ref{line:copylftScan2 12};
        \item
        lines~\ref{line:popLft2 12}--\ref{line:popLft4 12} complete the left move by erasing the top of the \emph{non $\blank$-filled left tape} because lines~\ref{line:copylftScan3 12}--\ref{line:copylftScan5 12} already put it on top of \ttt{scan}.
    \end{itemize}
\end{enumerate}

\begin{figure}[htbp]
\centering
\begin{framed}
\centering
\begin{lstlisting}[basicstyle=\ttfamily, numbers=left, numberstyle=\tiny, xleftmargin=10pt, stepnumber=1]
$\textcolor{gray}{\ttt{// the top of rgt becomes the currently scanned symbol}}$
if top(scan) = $\llangle \blank \rrangle$ { $\label{line:copyScanRgt1 rgt}$
  EMPTY(rgt, empty); $\label{line:copyScanRgt2 rgt}$
  if top(empty) = 0 { push[$\llangle\blank\rrangle$] rgt }}; $\label{line:copyScanRgt3 rgt}$ $\label{line:copyScanRgt4}$
if top(scan) = $\llangle \zero \rrangle$ { push[$\llangle \zero \rrangle$] rgt }; $\label{line:copyScanRgt5}$
if top(scan) = $\llangle \one \rrangle$ { push[$\llangle \one \rrangle$] rgt }; $\label{line:copyScanRgt6}$
$\textcolor{gray}{\ttt{// the currently scanned symbol becomes the top of lft}}$
EMPTY(lft, empty); $\label{line:copylftScan1}$
if top(empty) = 1 { push[$\llangle \blank \rrangle$] scan }; $\label{line:copylftScan2}$
if top(lft) = $\llangle \blank \rrangle$ { push[$\llangle \blank \rrangle$] scan }; $\label{line:copylftScan3}$ 
if top(lft) = $\llangle \zero \rrangle$ { push[$\llangle \zero \rrangle$] scan }; $\label{line:copylftScan4}$
if top(lft) = $\llangle \one \rrangle$ { push[$\llangle \one \rrangle$] scan }; $\label{line:copylftScan5}$
$\textcolor{gray}{\ttt{// pop the top symbol of lft, which is the new scanned symbol}}$
if top(empty) = 0 { $\label{line:popLft1}$
  if top(scan) = $\llangle \blank \rrangle$ { pop[$\llangle \blank \rrangle$] lft }; $\label{line:popLft2}$
  if top(scan) = $\llangle \zero \rrangle$ { pop[$\llangle \zero \rrangle$] lft }; $\label{line:popLft3}$
  if top(scan) = $\llangle \one \rrangle$ { pop[$\llangle \one \rrangle$] lft }} $\label{line:popLft4}$
\end{lstlisting}
 \caption{\ttt{MOVE}$_\leftarrow$ in its complete version.}
 \label{fig:FORNO move left empty complete implementation}
 \end{framed}
\end{figure}

The last extension of \ttt{MOVE}$\leftarrow$ is in Fig.~\ref{fig:FORNO move left empty complete implementation}. It can finally simulate also (1), and (4) in Fig.~\ref{fig:deltaAppliableTo}.
They are invoked  when \emph{the currently scanned character is $\blank$ and the tape to its right is $\blank$-filled}, regardless of the rest of the tape.

Fig.~\ref{fig:move left empty right} is an example to show how the final \ttt{MOVE}$\leftarrow$ in Fig.~\ref{fig:FORNO move left example empty right} simulates the instance of (1) in Fig.~\ref{fig:TM move left example empty right},
where \emph{the whole tape is infinitely $\blank$-filled}.
Analogously to the left case, assuming ``the right side of the tape is infinitely $\blank$-filled'' corresponds to having a single occurrence of $\textcolor{dkorange}{\blank}$ in the starting configuration of Fig.~\ref{fig:TM move left example empty right} which we \emph{invariantly} model by an empty \ttt{rgt} variable in Fig.~\ref{fig:FORNO move left example empty right}.
Moving the head to the left shows a new $\textcolor{violet}{\blank}$ in Fig.~\ref{fig:TM move left example empty right}, taken from the infinitely $\blank$-filled left part of the tape, which, however, must not show up in Fig.~\ref{fig:TM move left example empty right} as before. 

However, also $\textcolor{red}{\blank}$ must not be pushed on top of \ttt{rgt}; the reason is that an empty \ttt{rgt} must still represent the infinitely $\blank$-filled right part of the tape. We add Lines~\ref{line:copyScanRgt1 rgt}--~\ref{line:copyScanRgt3 rgt} in Fig.~\ref{fig:FORNO move left empty complete implementation} exactly to avoid pushing $\textcolor{red}{\blank}$ on \ttt{rgt}.

\begin{figure}[htbp]
\centering
\begin{framed}
  \centering
  \begin{subfigure}{0.9\textwidth}
    \centering
    \begin{tikzpicture}

        \node (A) at (0,0) {$(\textcolor{dkgreen}{\blank},\textcolor{red}{\blank},\textcolor{dkorange}{\blank})$};
        \node (B) at (6,0) {$(\textcolor{violet}{\blank},\textcolor{dkgreen}{\blank},\textcolor{dkorange}{\blank})$};

        \draw[->] (A) -- node[below] {move to the left} (B);
    \end{tikzpicture}
    \caption{A tape configuration before and after the head moves to the left.}
    \label{fig:TM move left example empty right}
 \end{subfigure}
 
 \vspace{\baselineskip}
 
 \begin{subfigure}{0.9\textwidth}
 \centering
 \begin{tikzpicture}
        \node (lft) at (-2,-4) {
        $\begin{array}{c}
             \left[\,\right] \\
             \phantom{\llangle \blank \rrangle} \\
             \phantom{\rotatebox{90}{::}} \\
             \phantom{\llangle \zero \rrangle} \\
             \phantom{\rotatebox{90}{::}} \\
             \phantom{\llangle \zero \rrangle} \\
             \ttt{lft}
        \end{array}$
        };
        \node (scan) at (-1,-4) {
        $\begin{array}{c}
             \textcolor{red}{\llangle \blank \rrangle} \\
             \rotatebox{90}{::} \\
             \left[\,\right] \\
             \phantom{\llangle \zero \rrangle} \\
             \phantom{\rotatebox{90}{::}} \\
             \phantom{\llangle \zero \rrangle} \\
             \ttt{scan}
        \end{array}$
        };
        \node (rgt) at (0,-4) {
        $\begin{array}{c}
             \left[\,\right] \\
             \phantom{\llangle \one \rrangle} \\
             \phantom{\rotatebox{90}{::}} \\
             \phantom{\llangle \zero \rrangle} \\
             \phantom{\rotatebox{90}{::}} \\
             \phantom{\rotatebox{90}{::}} \\
             \ttt{rgt}
        \end{array}$
        };

        \node (lft1) at (5,-4) {
        $\begin{array}{c}
             \left[\,\right] \\
             \phantom{\llangle \zero \rrangle} \\
             \phantom{\rotatebox{90}{::}} \\
             \phantom{\llangle \zero \rrangle} \\
             \phantom{\rotatebox{90}{::}} \\
             \phantom{\llangle \zero \rrangle} \\
             \ttt{lft}
        \end{array}$
        };
        \node (scan1) at (6,-4) {
        $\begin{array}{c}
             \textcolor{dkgreen}{\llangle \blank \rrangle} \\
             \rotatebox{90}{::} \\
             \textcolor{red}{\llangle \blank \rrangle} \\
             \rotatebox{90}{::} \\
             \left[\,\right] \\
             \phantom{\llangle \blank \rrangle} \\
             \ttt{scan}
        \end{array}$
        };

        \node (rgt1) at (7,-4) {
        $\begin{array}{c}
             \left[\,\right] \\
             \phantom{\textcolor{red}{\llangle \blank \rrangle}} \\
             \phantom{\rotatebox{90}{::}} \\
             \phantom{\llangle \one \rrangle} \\
             \phantom{\rotatebox{90}{::}} \\
             \phantom{\llangle \zero \rrangle} \\
             \ttt{rgt}
        \end{array}$
        };

        \draw[->] (lft.north) to[out = 22.5, in = 155.5] node[above] {\qquad\qquad\quad secondly, push \emph{a new}  $\textcolor{dkgreen}{\llangle\blank \rrangle}$} ([xshift=-0.15cm]scan1.north);
        \draw[->] ([xshift=0.15cm]scan.north) to[out = 50, in = 130] node[above] {preserves invariant} (rgt1.north);
        \draw[->] (rgt) -- node[above] {\ttt{MOVE}$_\leftarrow$} (lft1);
    \end{tikzpicture}

   \caption{\ForNo encoding of the tape configuration before and after a leftward move of the head.}
   \label{fig:FORNO move left example empty right}
  \end{subfigure}

 \caption{Simulating a leftward tape head move when the tape is \emph{infinitely $\blank$-filled} both to the right and to the left of the head.}
 \label{fig:move left empty right}
 \end{framed}
\end{figure}

\paragraph{Wrapping up.}
Let us observe that \ttt{MOVE}$_\downarrow$ would be just \ttt{skip}, and that
simulating (7) -- (12) in Fig.~\ref{fig:deltaAppliableTo} would require a definition of \ttt{MOVE}$_\rightarrow$ analogous to the one of  \ttt{MOVE}$_\leftarrow$.

Therefore, by Lemma~\ref{lemma:Correctness of SIMULATE}, iterating $\ttt{SIMULATE}$ $p(|x|)$ times (Line~\ref{line:compile:simulate} in Fig.~\ref{fig:compile}) simulates every transition of a given \TM $T$ without violating the constraints on \ttt{normal} variables: \ttt{p} is read-only and is the only variable leading an iteration.

The correctness of $\llbracket \cdot \rrbracket$ and, hence, \ForNo\ completeness follow as corollaries.

\begin{lemma}[Correctness of $\llbracket \cdot \rrbracket$]
Let $T \in \TM^{\normalfont\textsf{ptime}}$.
Let $q_s$ be the starting local state of $T$.
For every input string $x \in \{\zero,\one\}^*$,
if $T \vdash (q_s,(\epsilon,\blank,x)) \rightsquigarrow^* C_f$ (Def.~\ref{definition:Computation step}),
for some final configuration $C_f$,
then
$$
\langle \llbracket T \rrbracket
      , (\emptyset[\ttt{rgt} \rightarrow \llangle x \rrangle],0)
\rangle \Downarrow \tau
$$
for some $\tau$, such that $\tau \simeq C_f$.
\end{lemma}

\begin{theorem}[\ForNo is complete w.r.t. \FP]\label{theorem:completenessPTM}
Let $f \in \FP$. Then $f$ is \emph{soundly} computable in \ForNo.
\end{theorem}

\begin{remark}[Concerning the cleanliness of the simulation]
Even when a polynomial-time \TM $T$ computes a bijection $f$, the simulation by $\llbracket T \rrbracket$ is not clean. This means that $\llbracket T \rrbracket$ leaves garbage, i.e., it does not reset variables not holding the result to their initial value. For instance, \texttt{q} and \texttt{scan} are not reset to $[\,]$.
Therefore, a natural question becomes:
\begin{quote}
``Can polynomial-time \TMs that compute bijections be simulated cleanly, i.e., without leaving garbage?''
\end{quote}
Section~\ref{section:twowaybijections} gives a positive answer for \textsf{Two-way bijections}, but leaves the general case open because closely related to the existence of \textsf{One-way bijections}.
\end{remark}

\section{\ForNo characterizes \twowaybs}\label{section:twowaybijections}
We recall the definitions of \textsf{One-way} and \twowayb from \cite{TheComplexityTheoryCompanion:02}.

\begin{definition}[\textsf{One-way} and {\textsf{Two-way}}]
A bijection $f: \{\zero,\one\}^* \to \{\zero,\one\}^*$ is:
\begin{enumerate}
    \item \honest if two polynomials $q,b$ exist s.t. $\forall x \in\{\zero,\one\}^*$, $|f(x)| \leq q(|x|)$ and $|x| \leq b(|f(x)|)$;
    \item {\normalfont\textsf{One-way}} if both $f$ and $f^{-1}$ are \honest, but $f$ is in \FP while $f^{-1}$ is not.
    \item {\normalfont\textsf{Two-way}} if both $f$ and $f^{-1}$ are \honest and in \FP.
\end{enumerate}
\end{definition}

Intuitively, $f$ is \honest if and only if, for every input $x$, the lengths of $f(x)$ and $x$ each other polynomially apart \cite{KKO:TCS1985,TheComplexityTheoryCompanion:02}.
The reason for requiring them to be ``honest'' is to identify a class of functions which is a good candidate to include both \twoway and \onewayfs, assuming that the latter class exists, in order to look for intrinsic features able to separate one from the other.
The following non-bijective function illustrates how the polynomial length condition in the definition of honesty can fail. Let $f:\{\one\}^*\to\{\one\}^*$ be defined by
\[f(x) = 
\underbrace{1\ldots 1}_{\text{$\lceil \log (|x|+1) \rceil$ times}}    
\] 
Here $|f(x)|=\lceil\log(|x|+1)\rceil$, so no polynomial in $|f(x)|$ bounds $|x|$ for every $x$. Thus, $f$ fails the honesty length condition.

We now show that \ForNo computes with zero-garbage all and only the \twowaybs.

To this end, we first define a program $\texttt{COPY}(x,y)$ as in Fig.~\ref{fig:def of COPY}. For every pair of variables $x,y$, s.t. $x\neq y$, it copies the content of any variable $x$ into $y$, under the assumption
that $x$ encodes a string over $\{\blank,\zero,\one\}$ and $y$ is empty, i.e.
\[
\langle \ttt{COPY}(x,y), \sigma \rangle \Downarrow \tau \enspace ,
\]
for every $s\in\{\blank,\zero,\one\}^*$, 
and every sound state $\sigma$ s.t. $\sigma(x) = \llangle s \rrangle$ and $\sigma(y) = [\,]$, where $\tau$ is a sound state s.t. $\tau(y) = \sigma(x)$ and $\tau(v) = \sigma(v)$, for every $v\neq y$.

The reason is that, if $x$ encodes a string over $\{\blank,\zero,\one\}$, then it is a stack whose elements belong to $\{0,1,2\}$ (cf. Definition~\ref{definition:Encoding strings as stacks}). Therefore \ttt{rof}  performs one iteration for each element of $x$, scanning $x$ from bottom to top. Every iteration executes the $i$-th body when scanning $i$ (cf. Fig.~\ref{fig:semantic}).
For example, if \ttt{rof} scans $\llangle \blank \rrangle = 0$, then \ttt{push[0] $y$} is executed, pushing $\llangle \blank \rrangle$ onto $y$. 
Using \ttt{rof} and not \ttt{for} is crucial to obtain the elements of $y$ in the same order as in $x$.

\begin{theorem}
\label{theorem:forno_characterize_two-way}
A bijection $f: \{\zero,\one\}^* \to \{\zero,\one\}^*$ is a \twowayb  if and only if \ForNo computes $f$ with zero-garbage.
\end{theorem}
\begin{proof}
\begin{itemize}
    \item \emph{``If direction''.}
Let $P_f \in \ForNo$ compute a bijection $f$ with zero-garbage. Therefore, due to the reversibility, $-P_{f}$ computes $f^{-1}$ (Theorem~\ref{theorem:inverseProgramInverseFunctions}).
The \FP-soundness of \ForNo (Theorem~\ref{theorem:FPTIME-soundness}) implies that both $f$ and $f^{-1}$ are in \FP. 
It remains to prove that both $f$ and $f^{-1}$ are \honest. $f$ is \honest because:
\begin{enumerate}
    \item since $f$ is in \FP, there exists $p$ s.t. $|f(x)| \leq p(|x|)$ for every $x$;
    \item by definition, since $f^{-1}$ is also in \FP, there exists $q$ s.t. $|f^{-1}(y)| \leq q(|y|)$ for every $y$. Since $f$ is a bijection, for every $x$, replacing $f(x)$ for $y$ we get $|f^{-1}(f(x))| \leq q(|f(x)|)$, meaning that $|x| \leq q(|f(x)|)$.
\end{enumerate}
Of course, $f^{-1}$ is \honest for similar reasons.

\begin{figure}[htbp]
    \centering
\begin{framed}
\centering

    \begin{subfigure}{0.9\textwidth}
        \centering
\begin{lstlisting}
normal $x$ {rof $x$ {push[0] $y$} {push[1] $y$} {push[2] $y$}}
\end{lstlisting}
	\caption{\ttt{COPY($x$,$y$)} copies a variable $x$ into a variable $y$.}
	\label{fig:def of COPY}
    \end{subfigure}

\vspace{\baselineskip}

    \begin{subfigure}{0.9\textwidth}
        \centering
        \begin{tikzpicture}[scale=0.8]
		\draw[draw = black] (0,0) rectangle ++(1,1.5) node[pos=.5] {$P_f$};
        \draw[dotted] (-0.5,0.5) -- (0,0.5);
        \node[draw = none, anchor = mid east] at (-0.5,0.5) {$\ldots = [\,]$};
        \draw (-0.5,1) -- (0,1);
        \node[draw = none, anchor = mid east] at (-0.5,1) {$\ttt{x} = \llangle x \rrangle$};
        \draw (-0.5,2) -- (1.5,2) -- (3,1.25) -- (3.5,1.25);
        \node[draw = none,anchor = mid east] at (-0.5,2) {$\ttt{fx} = [\,]$};
        \draw[dotted] (1,0.5) -- (7,0.5);
        \draw (1,1) -- (1.5,1);
        \node[draw = none] at (2.25,1) {$\llangle f(x) \rrangle$};
        \draw (3,1) -- (3.5,1);
        \draw[draw = black] (3.5,0.75) rectangle ++(1,0.75) node[pos=.5] {\ttt{COPY}};
        \draw (4.5,1.25) -- (5,1.25) -- (6.5,2) -- (8.5,2);
        \node[draw = none,anchor = mid west] at (8.5,2) {$\llangle f(x) \rrangle = \ttt{fx}$};
        \draw (4.5,1) -- (5,1);
        \node[draw = none] at (5.75,1) {$\llangle f(x) \rrangle$};
        \draw (6.5,1) -- (7,1);
        \draw[draw = black] (7,0) rectangle ++(1,1.5) node[pos=.5] {$-P_f$};
        \draw (8,1) -- (8.5,1);
        \node[draw = none, anchor = mid west] at (8.5,1) {$\llangle x \rrangle = \ttt{x}$};
        \draw (8,0.5) -- (8.5,0.5);
        \node[draw = none, anchor = mid west] at (8.5,0.5) {$[\,] = \ldots$};
        \draw[draw = black] (-0.25,-0.25) rectangle ++(8.5,2.5);
        \node[below, anchor = north] at (4, -0.25) {$B[P_f]$};
	\end{tikzpicture}
	\caption{Bennett trick applied to $P_f$ yields $B[P_f]$.}
	\label{fig:bennet}
    \end{subfigure}

\vspace{\baselineskip}

\begin{subfigure}{0.9\textwidth}
        \centering
\begin{tikzpicture}[scale=0.9]
		\draw[draw = black] (0,0) rectangle ++(1.5,2) node[pos=.5] {$B[P_{f^{-1}}]$};
		\draw[dotted] (-0.5,0.5) -- (0,0.5);
        \node[draw = none, anchor = mid east] at (-0.5,0.5) {$\ldots = [\,]$};
        \draw (-0.5,1) -- (0,1);
        \node[draw = none, anchor = mid east] at (-0.5,1) {$\ttt{x} = [\,]$};
        \draw (-0.5,1.5) -- (0,1.5);
        \node[draw = none, anchor = mid east] at (-0.5,1.5) {$\ttt{fx} = \llangle f(x) \rrangle$};
        \draw[dotted] (1.5,0.5) -- (2,0.5);
        \node[draw = none, anchor = mid west] at (2,0.5) {$[\,] = \ldots$};
        \draw (1.5,1) -- (2,1);
        \node[draw = none, anchor = mid west] at (2,1) {$\llangle x \rrangle = \ttt{x}$};
        \draw (1.5,1.5) -- (2,1.5);
        \node[draw = none, anchor = mid west] at (2,1.5) {$\llangle f(x) \rrangle = \ttt{fx}$};
	\end{tikzpicture}
\caption{Bennett trick applied to $P_{f^{-1}}$ yields $B[P_{f^{-1}}]$.}
\label{fig:two_bennet}
\end{subfigure}

\vspace{\baselineskip}
    
    \begin{subfigure}{0.9\textwidth}
        \centering

\begin{tikzpicture}[scale=0.8]
    
		\draw[draw = black] (0,0) rectangle ++(1.75,2) node[pos=.5] {$B[P_f]$};
		\draw[dotted] (-0.5,0.5) -- (0,0.5);
        \node[draw = none, anchor = mid east] at (-0.5,0.5) {$\ldots = [\,]$};
        \draw (-0.5,1) -- (0,1);
        \node[draw = none, anchor = mid east] at (-0.5,1) {$\ttt{x} = \llangle x \rrangle$};
        \draw (-0.5,1.5) -- (0,1.5);
        \node[draw = none, anchor = mid east] at (-0.5,1.5) {$\ttt{fx} = [\,]$};
        \draw[dotted] (1.75,0.5) -- (2.25,0.5);
        \node[draw = none] at (3,0.5) {$[\,]$};
        \draw[dotted] (3.75, 0.5) -- (4.25,0.5);
        \draw (1.75,1) -- (2.25,1);
        \node[draw = none] at (3,1) {$\llangle x \rrangle$};
        \draw (3.75, 1) -- (4.25,1);
        \draw (1.75,1.5) -- (2.25,1.5);
        \node[draw = none] at (3,1.5) {$\llangle f(x) \rrangle$};
        \draw (3.75, 1.5) -- (4.25,1.5);
        \draw[draw = black] (4.25,0) rectangle ++(1.75,2) node[pos=.5] {$-B[P_{f^{-1}}]$};
        \draw[dotted] (6,0.5) -- (6.5,0.5);
        \node[draw = none, anchor = mid west] at (6.5,0.5) {$[\,] = \ldots$};
        \draw (6,1) -- (6.5,1);
        \node[draw = none, anchor = mid west] at (6.5,1) {$[\,] = \ttt{x}$};
        \draw (6,1.5) -- (6.5,1.5);
        \node[draw = none, anchor = mid west] at (6.5,1.5) {$\llangle f(x) \rrangle = \ttt{fx}$};
        \draw[draw = black] (-0.25,-0.25) rectangle ++(6.5,2.5);
        \node[below, anchor = north] at (2.75, -0.25) {$R_f$};
	\end{tikzpicture}
	\caption{Sequentially composing $B[P_f]$ and $-B[P_{f^{-1}}]$.}
	\label{fig:mccarthy_f}
    
    \end{subfigure}

    \caption{Zero-garbage computation of a \twowayb $f$ in \ForNo.}
    \label{fig:cleanTwoWay}

\end{framed}
\end{figure}

\item \emph{``Only if direction''.}
Let $f$ be a \twowayb. Therefore, by definition, $f$ and $f^{-1}$ are in $\FP$.
From the \FP-completeness (Theorem~\ref{theorem:completenessPTM}) both $P_f$ and $P_{f^{-1}}$ exist in \ForNo that compute $f$ and $f^{-1}$, respectively. Without loss of generality we assume that
(i) \ttt{x} is the input/output variable of $P_f$;
(ii) \ttt{fx} is the input/output variable of $P_{f^{-1}}$;
(iii) \ttt{fx} is not in $P_f$ and \ttt{x} is not in $P_{f^{-1}}$. Then, for every $x\in\{\zero,\one\}^*$ both
\[
\text{$\langle P_f, (\varnothing[\ttt{x} \to \llangle x \rrangle],0) \rangle \Downarrow \tau$ such that $\tau(\ttt{x}) = \llangle f(x) \rrangle$} \enspace ,
\]
and
\[
\text{$\langle P_{f^{-1}}, (\varnothing[\ttt{fx} \to \llangle f(x) \rrangle],0) \rangle \Downarrow \omega$ such that $\omega(\ttt{fx}) = \llangle x \rrangle$} \enspace ,
\]
where both $\tau$ and $\omega$ are sound states.

\par
Using the reversible programming technique commonly known as ``Bennett trick'', we define $B[P_f]$ as
\[
B[P_f] = P_f \ttt{;COPY(x,fx);}-P_f
\] 
and $B[P_{f^{-1}}]$ as
\[
B[P_{f^{-1}}] = P_{f^{-1}} \ttt{;COPY(fx,x);}-P_{f^{-1}} 
\enspace ,
\]
Fig.~\ref{fig:bennet} illustrates the behavior of $B[P_f]$,  showing that 
\begin{enumerate}
    \item $P_f$ computes $f$ applied to $x$, eventually setting the input variable $\ttt{x}$ to $\llangle f(x)\rrangle$;
    \item \ttt{COPY(x,fx)} saves a copy of $\llangle f(x)\rrangle$ into $\ttt{fx}$; 
    \item $-P_f$ restores $\ttt{x}$ to the input $\llangle x\rrangle $ and all the auxiliary variables to $[\,]$.
\end{enumerate} 
\noindent
Formally:
\[
\langle B[P_f] , (\varnothing[\ttt{x} \to \llangle x \rrangle],0)\rangle \Downarrow (\varnothing[\ttt{x} \to \llangle x \rrangle,\ttt{fx} \to \llangle f(x) \rrangle],0) \enspace .
\]
$B[P_{f^{-1}}]$ behaves analogously:
 \[
\langle B[P_{f^{-1}}] , (\varnothing[\ttt{fx} \to \llangle f(x) \rrangle],0)\rangle \Downarrow (\varnothing[\ttt{fx} \to \llangle f(x) \rrangle, \ttt{x} \to \llangle x \rrangle],0)
 \]
as in Fig.~\ref{fig:two_bennet}. Therefore, its inverse $-B[P_{f^{-1}}]$ is s.t.
\[
\langle -B[P_{f^{-1}}] ,  (\varnothing[\ttt{fx} \to \llangle f(x) \rrangle, \ttt{x} \to \llangle x \rrangle],0) \rangle \Downarrow (\varnothing[\ttt{fx} \to \llangle f(x) \rrangle],0) \enspace .
 \]

\par
By sequentially composing $B[P_f]$ and $-B[P_{f^{-1}}]$ as in Fig.~\ref{fig:mccarthy_f} we obtain $R_f = B[P_f]\ttt{;}-B[P_{f^{-1}}]$ s.t.: 
\[
\langle R_f , (\varnothing[\ttt{x} \to \llangle x \rrangle],0)\rangle \Downarrow (\varnothing[\ttt{fx} \to \llangle f(x) \rrangle],0)
\]
which \emph{computes $f$ with zero-garbage}.
\qed
\end{itemize}
\end{proof}

\begin{figure}[h!]
    \centering
    \begin{framed}
        
    \centering
    \begin{lstlisting}
for x {push[1] y; for y {push[1] z}}                  (1)
for x {for y {push[1] z}; for z {pop[1] y}}           (2)
\end{lstlisting}
\caption{Examples of programs proposed for \ForNo$^+$.}
    \label{fig:programs in ForNo we'd like to have}
\end{framed}
\end{figure}

\section{Conclusion}\label{section:conclusion}
\ForNo is a reversible imperative programming language which is sound and complete w.r.t. \FP.  
Using the reversibility of \ForNo, we have shown that it characterizes the \twowaybs by means of zero-garbage program executions.

As with many other \textsf{ICC} computational models, programming with \ForNo can be challenging due, at least, to the need for always-terminating iterations, along with syntactical constraints.

Ongoing work is to design a context sensitive grammar generating a language $\ForNo^+$, to ease writing programs, as compared to \ForNo, possibly increasing the algorithmic expressiveness.
On the one hand, we aim at eliminating \ttt{normal} blocks. On the other hand, as an example, we aim at including programs like the ones in Fig.~\ref{fig:programs in ForNo we'd like to have}, because they are harmless. Incrementing \ttt{y}, which leads an iteration does not harm \FP-soundness in \ttt{(1)}. Likewise, the cyclic dependency between \ttt{y} and \ttt{z} in \ttt{(2)} is harmless because \ttt{y} is morally constant. In particular, programs like \ttt{(1)} and \ttt{(2)} would greatly simplify the emulation of \TM.

Both Marion's \ICC system for an \FP imperative computational model \cite{DBLP:conf/lics/Marion11} and \emph{Variable control/cyclic} dependencies \cite{Kristiansen2004OnTC,DBLP:journals/jcss/KasaiA80} are the natural starting points for a grammar of $\ForNo^+$ which, crucially, must control how fast the values in the variables of $\ForNo^+$ \emph{both} increase, \emph{and} decrease.

\bibliographystyle{plain}
\bibliography{bibliography.bib}

\appendix
\section{\textsf{Rocq} proof of Lemma~\ref{lemma:pop_push_inverses}}\label{section:coq}
Lemma~\ref{lemma:pop_push_inverses} states that, for every natural number $n$, stack $s$ of natural numbers, and error-counter value $c$, the functions $\operatorname{pop}_n$ and $\operatorname{push}_n$ undo one another in both orders. The Rocq development below defines these operations on pairs of a list and a counter and proves the two corresponding identities, named \texttt{pred\_inv\_succ} and \texttt{succ\_inv\_pred}. The lemma supplies the primitive inverse step used in the proof that \ForNo programs are reversible (Theorem~\ref{theorem:ForNo is reversible}). The listing checks these two identities; it does not formalize the complete \ForNo semantics, the \TM simulation, the complexity arguments, or Theorem~\ref{theorem:forno_characterize_two-way}.

\begin{lstlisting}[language=Coq]
Require Import List.

Definition pop (n : nat) (lc : list nat * nat) : (list nat * nat) :=
match lc with
| (l, c) =>
  match c with 
  | 0 => match l with
    | nil  => (nil, 1)
    | cons h t => match Nat.eqb n h with
       | false => (l,1)
       | true  => (t, 0)
       end
    end
  | S m => match l with 
    | nil  => (l, S (S m))
    | cons h t => match Nat.eqb n h with
       | false => (l, S (S m))
       | true => (l, S m)
       end
    end
  end
end .

Definition push (n : nat) (lc : list nat * nat) : list nat * nat :=
match lc with
| (l, c) =>
  match c with
  | 0 => (cons n l, 0)
  | S m => match l with
    | nil  => (l, m)
    | cons h t => match Nat.eqb n h with
      | false => (l, m)
      | true => (l, S m)
      end
    end
  end 
end .

Theorem pred_inv_succ: forall n l c, pop n (push n (l,c)) = (l,c).
Proof.
intros.
destruct c.
+ simpl.
  rewrite PeanoNat.Nat.eqb_refl.
  auto.
+ destruct l.
  - destruct c.
    * auto.
    * auto.
  - simpl.
    destruct (Nat.eqb n n0) eqn:eqb.
    * simpl. rewrite eqb. auto.
    * simpl. 
      destruct c.
      ** rewrite eqb. auto.
      ** rewrite eqb. auto.
Qed.

Theorem succ_inv_pred: forall n l c, push n (pop n (l,c)) = (l,c).
Proof.
intros.
destruct c.
+ destruct l.
  - simpl. auto.
  - simpl.
    destruct (Nat.eqb n n0) eqn:eqb.
    * simpl. 
      apply PeanoNat.Nat.eqb_eq in eqb.
      rewrite eqb.
      auto.
    * simpl.
      rewrite eqb.
      auto.
+ destruct l.
  - simpl. auto.
  - simpl.
    destruct (Nat.eqb n n0) eqn:eqb.
    * simpl.
      rewrite eqb.
      auto.
    * simpl.
      rewrite eqb.
      auto.
Qed.
\end{lstlisting}

\end{document}